\PassOptionsToPackage{pdfversion=1.7}{hyperref}
\documentclass[manuscript,screen]{acmart}
\setcopyright{none}
\acmJournal{TOIS}
\usepackage{amsmath,mathtools,booktabs,graphicx}
\usepackage{float}
\usepackage{array}
\usepackage{microtype}
\newsavebox{\targetOnlyComparisonTableBox}
\AtBeginDocument{
  \setlength{\headheight}{21pt}
  \raggedbottom
  \setlength{\intextsep}{6pt}
}
\title{Diagnosing Cross-Domain Gains in LLM-Enhanced Sequential Recommendation}
\begin{document}

\author{Ruiying Liu}
\email{liuruiying79@stu.xmu.edu.cn}
\affiliation{%
  \institution{Xiamen University}
  \city{Xiamen}
  \country{China}
}

\author{Dandan Chen}
\email{chendandan@stu.xmu.edu.cn}
\affiliation{%
  \institution{Xiamen University}
  \city{Xiamen}
  \country{China}
}

\author{Jingyuan Liu}
\authornote{Corresponding author.}
\email{jingyuan@xmu.edu.cn}
\affiliation{%
  \institution{Xiamen University}
  \city{Xiamen}
  \country{China}
}

\begin{abstract}
Large language model (LLM) embeddings provide semantic information for items with sparse interaction histories, but improvements from LLM-enhanced cross-domain recommenders do not by themselves establish that transferable preferences have been learned. We examine the additional value of source-domain behavior when the LLM item embeddings are fixed. Our diagnostic framework covers item adapters, shared user embeddings, and mixed behavior sequences, using identity permutation, semantic permutation, inference-time source removal, auxiliary-only source training, and regularization replacement controls. For three Amazon domain pairs, LLM‑enhanced models yield 7.85–10.40 percentage points in Recall@10 over SASRec, delivering long‑tail gains, whereas the additional gains of cross-domain models vary across tasks and comparison baselines. With multiple‑comparison correction, no detectable effects emerge from user matching or source‑domain semantic correspondence. Single-domain counterparts reproduce most of the point-estimate gains of cross-domain models; relative to them, material source-domain gains (10\% or more) are excluded in every setting, whereas noticeable gains (5–10\%) remain possible on Dataset 1. The largest upper confidence bound (2.86 percentage points) lies below every lower bound of LLM-SA's Recall@10 gain over SASRec. Implementation choices produce changes comparable to the cross-domain increments. These findings motivate stronger baselines and diagnostic controls before attributing gains to cross-domain preference transfer.
\end{abstract}

\maketitle

\section{Introduction}

Sequential recommendation predicts a user's next interaction from their preceding behavior~\cite{ref03}.
Although sequential recommendation has been widely applied across many domains and has developed rapidly, the long-tail problem and data sparsity continue to limit recommendation performance, making it difficult for models to fully capture users' true preferences and underlying behavioral intentions~\cite{ref03,ref06}.
Large language models (LLMs) offer an additional source of information by encoding item titles and descriptions.
Single-domain methods such as LLM-ESR~\cite{ref02} and LLMEmb~\cite{ref01} combine these semantic representations with interaction-based learning to improve recommendation in sparse settings. LLM2Emb~\cite{ref09} uses cross-attention to align model embeddings with user preferences and introduces a popularity-gated network that assigns greater weight to LLM semantic embeddings for long-tail items to compensate for sparse interactions. However, these methods are all based on single-domain sequential recommendation: they use item data and user interactions only from the current domain, without using user behavior or semantic knowledge from other domains. LLMs, in contrast, can establish rich, domain-independent semantic connections and enable the transfer of user preferences across domains~\cite{ref17,ref14}. Once such representations are available, an important question remains: how much additional value does behavior from another domain provide?

Recent cross-domain methods use LLMs to connect information across domains through prompts, semantic representations, and user profiles. LLM4CDR~\cite{ref15}, for example, constructs prompts from source-domain histories and shared features, while LLM4CDSR~\cite{ref17} incorporates item semantics and cross-domain preference profiles into sequential modeling. These approaches motivate the use of source-domain information, but an improvement over a single-domain baseline has several possible explanations. A cross-domain model may exploit transferable preferences, gain additional capacity, benefit from auxiliary training, or respond differently to regularization and optimization. The performance difference alone does not distinguish these explanations.

This study examines the attribution of cross-domain gains when the underlying LLM item embeddings are fixed. We consider three representation channels: item adapters trained across domains, user embeddings shared across overlapping users, and sequences combining source- and target-domain behavior. Our analysis asks three questions. First, how much do these models improve over LLM-enhanced single-domain baselines, particularly their corresponding target-only variants? Second, do the improvements depend on correct cross-domain user matching, item semantics, or access to source behavior during prediction? Third, how sensitive are these comparisons to temporal splitting, candidate construction, and implementation choices?

We address these questions through five types of diagnostic controls: identity permutation, semantic permutation, inference-time source removal, auxiliary-only source training, and regularization replacement. Each control tests a particular dependence of a model's performance. For example, identity permutation probes the value of correct user matching, whereas inference-time source removal probes the use of source inputs at prediction time. These controls do not form an exhaustive decomposition of transfer mechanisms: a model may learn population-level information without relying on individual user matches, and source information may already have been incorporated into its parameters during training.

Experiments on three Amazon domain pairs show substantial gains for the LLM-enhanced single-domain baseline over SASRec~\cite{ref04}, but additional gains from cross-domain models depend on the task and baseline. On Dataset~1 under the random split, LLM4CDSR improves Recall@10 over LLM-SA by 4.19 percentage points. Adding a causal attention mask to LLM4CDSR to match LLM-SA's masking setup reduces this Recall@10 gap to 1.64 percentage points. Compared with its target-only variant, LLM4CDSR-TargetOnly, the full model gains 1.11 percentage points in Recall@10 under the random split. For this comparison, the 95\% confidence intervals are $[-0.0046,\,0.0264]$ under the random split and $[-0.0171,\,0.0132]$ under the chronological split. The random-split interval includes zero and remains compatible with a meaningful positive gain. We present the random-split results across the three datasets as the main evidence and use the chronological evaluation on Dataset~1 as a robustness check. This distinction matters because, under the random split, 85.9\% of Dataset 1 test samples have a training interaction from the same user after the prediction timestamp.

The main contributions of this paper are as follows:

\begin{enumerate}
\item We develop an evaluation protocol for long-tail cross-domain sequential recommendation in which each sample's input history contains only interactions strictly before its target interaction. With the LLM item semantic embeddings held fixed, we construct matched baselines and five types of diagnostic controls for the item adapter, shared user embedding, and cross-domain mixed-sequence channels. User identity permutation and item semantic permutation test the role of cross-domain correspondences. Removing source-domain inputs at inference tests whether the model relies on those inputs. Retaining source-domain auxiliary training while removing the source-domain portions of overlapping users' mixed sequences tests the role of sequence mixing. The weight decay control tests whether simple regularization can achieve similar performance. The main experiments use random negatives, and we also evaluate Dataset~1 using popularity-matched negatives based on item interaction counts in the training set. All models use the same candidate sets within each evaluation setting. Random, Pop, and InvPop serve as training-free baselines to assess how sensitive the evaluation results are to item popularity.

\item We use matched baselines and targeted controls to examine the sources of cross-domain gains. Experiments on three datasets show that the choice of baseline can substantially change how these gains are assessed. LLM semantic embeddings are the main driver of performance improvements in long-tail recommendation. Most of the gains that cross-domain models achieve over the LLM-enhanced baseline can be reproduced by single-domain variants of the same models, including variants trained only in the target domain and LLM-SA-Adapter with $\lambda_{\mathrm{src}}=0$. On Dataset~1, LLM4CDSR improves Recall@10 by 4.19 percentage points over LLM-SA and by only 1.11 percentage points over its target-only variant. We compare overall Recall@10 between cross-domain models and their architecture-matched controls. The largest upper endpoint of the resulting 95\% confidence intervals is 2.86 percentage points, below the smallest lower endpoint of the confidence intervals for the Recall@10 gain of LLM-SA over SASRec. With the importance threshold \(\delta\), material-level source-domain gains are excluded in every setting, and the only comparison that is material in every setting is the Recall@10 gain of the LLM-enhanced baseline over SASRec. Moreover, our controls do not establish that preserving correct cross-domain user pairings or the original correspondence between source-domain item semantics and interactions yields consistent positive gains. On Dataset~1, the dual-branch adapter with source-domain recommendation supervision disabled still outperforms LLM-SA with popularity-matched negatives. On Dataset~2, removing source-domain inputs from LLM4CDSR at inference increases the Recall@10 point estimate by 1.53\% relative to the full model. The difference is not statistically significant after Holm correction ($p=0.4730$). On Dataset~3, LLM-S4C has a lower Recall@10 than LLM-SA. When the shared user embeddings are updated only in the target domain with weight decay, LLM-S4C-Target-WD achieves a mean Recall@10 close to that of LLM-SA. These results suggest that model architecture and regularization may explain some of the performance gains. The exact sources of these gains and whether effective cross-domain transfer occurs remain unclear.

\item We find that performance changes caused by baseline implementation details are comparable in magnitude to the additional gains from the cross-domain channels when LLM semantic embeddings are already used. These changes can even exceed some of the performance gaps between cross-domain methods and the LLM-enhanced baseline. With popularity-matched negatives and under the strict chronological split, cross-domain models still show no clear additional advantage over their matched single-domain variants. Nonsignificant differences and similar point estimates are insufficient to establish model equivalence or rule out transfer effects. Taken together, these findings call for greater care when attributing cross-domain performance gains in the settings studied. Where uncertainty remains substantial, the magnitude and mechanisms of potential transfer effects require further investigation.
\end{enumerate}

\section{Related Work}

\subsection{Traditional Sequential Recommendation}

The main goal of sequential recommendation is to identify temporal relationships in users' historical interaction sequences and predict items with which users may interact in the future. Early methods based on frequent patterns~\cite{ref20} and Markov chains~\cite{ref21} are simple to implement but have difficulty modeling long-range behavioral dependencies. Representative models such as GRU4Rec~\cite{ref05}, DACNN~\cite{ref23}, SASRec~\cite{ref04}, and BERT4Rec~\cite{ref24} use deep learning techniques, including recurrent neural networks, convolutional neural networks, and Transformer attention mechanisms, to capture short and long term temporal dependencies and model nonlinear behavior patterns. SASRec and BERT4Rec have become widely used backbone models. Building on these backbones, subsequent studies have developed many variants using disentangled attention mechanisms, hierarchical disentanglement of attention heads, calibrated weights, and contrastive learning~\cite{ref26,ref27,ref28}. Although these deep sequential recommendation methods perform well in most settings, their learning depends heavily on collaborative user--item interaction data. In long-tail settings, sparse interactions make it difficult for them to fully capture useful preference information.

\subsection{LLMs for Single-Domain Sequential Recommendation}

LLMs can introduce rich external semantic knowledge, compensate for insufficient interaction data in long-tail settings, reduce the dependence of sequential recommendation on collaborative interaction signals, and provide more reliable representations for long-tail users and items. LLM applications in single-domain sequential recommendation mainly follow three approaches~\cite{ref03}. The first approach uses an LLM directly as the recommendation module to independently generate recommendation lists from users' interaction sequences. For example, P5~\cite{ref30} converts different types of recommendation data into natural-language sequences and directly generates recommendation lists, while GenRec~\cite{ref31} uses the contextual understanding ability of LLMs to analyze user interaction sequences, identify user preferences, and generate suitable item recommendations. The second approach uses semantic representations produced by LLMs to add semantic information to item embeddings for initialization and enhancement. For example, LLM-ESR~\cite{ref02} combines item semantic information and collaborative signals through dual-view modeling and further improves user preference representations through retrieval-augmented self-distillation. LLMEmb~\cite{ref01} uses Supervised Contrastive Fine-Tuning (SCFT) with attribute-level data augmentation and Recommendation Adaptation Training (RAT) to preserve the full semantic information while adapting to collaborative signals. SAID~\cite{ref13} uses a projector to convert item IDs into embedding vectors, feeds them to an LLM, and constrains the model to generate item description text, thereby retaining fine-grained semantic information. The third approach uses LLMs for data augmentation to alleviate data sparsity and cold-start problems. FineRec~\cite{ref33} extracts attribute--opinion pairs from reviews with an LLM to capture user preferences and model item characteristics at a fine-grained attribute level. For few-shot recommendation, ReLLa~\cite{ref34} uses semantic user behavior retrieval to improve the quality of test inputs and introduces retrieval-enhanced instruction tuning to augment training samples. LLM4DSR~\cite{ref35} uses an LLM to identify noisy items and propose replacements, then uses high-confidence outputs to correct interaction sequences. Among LLM-enhanced sequential recommendation studies, the second approach improves representations by introducing external semantic signals, while the third compensates for insufficient original data through data augmentation. Both approaches can alleviate the difficulties of recommending long-tail items, but the studies discussed above model only a single domain and do not explore or use cross-domain information.
\subsection{LLM-Enhanced Cross-Domain Sequential Recommendation}

Traditional cross-domain sequential recommendation models and LLM-enhanced methods each have their strengths. Traditional cross-domain methods are effective at capturing collaborative signals and can use source-domain user--item interaction knowledge to provide useful information for the target domain~\cite{ref11}, thereby alleviating target-domain data sparsity~\cite{ref10}. EMCDR~\cite{man2017emcdr} learns a nonlinear mapping from the paired embeddings of overlapping users to infer cold-start users' target-domain embeddings from their source-domain embeddings. C$^2$DSR~\cite{cao2022c2dsr} models single-domain and cross-domain interaction sequences and uses a contrastive objective to strengthen the relationship between the corresponding user representations. However, these methods depend heavily on interactions and still struggle to learn adequate item representations for long-tail items with very few target-domain interaction records, even with cross-domain transfer. LLM-enhanced methods are effective at extracting fine-grained semantic information and can directly alleviate the difficulties caused by insufficient interactions with long-tail items at the semantic level, but do not fully capture collaborative relationships across domains. Recent studies that use LLMs for cross-domain recommendation mainly follow several directions. The first transfers knowledge in the source-domain  by directly optimizing prompts; for example, LLM4CDR~\cite{ref15} builds prompts from source-domain historical sequences and features shared by the source and target domains. The second direction uses task adaptation training to improve the cross-domain transfer ability of LLMs. CD-LLMCARS~\cite{ref36} uses lightweight LoRA fine-tuning on datasets containing target data from multiple domains to adapt LLMs to cross-domain tasks, and GenCDR~\cite{ref16} proposes a two-stage LoRA fine-tuning framework to adapt LLMs to cross-domain tasks through item semantic encoding and  modeling of universal and domain-specific interests. LLM4CDSR~\cite{ref17} uses a unified LLM representation module to generate item semantic embeddings for multi-domain settings, providing auxiliary semantic information for items. On the user side, it uses a hierarchical LLM profile module to generate text summaries of users' overall cross-domain preferences offline. LIPA~\cite{ref37} uses an LLM to generate separate text summaries of stable user preferences and core product topics, constructing shared semantic representations that can be used across domains. LLMs are also used in other innovative cross-domain modeling approaches. AgentCF++~\cite{ref38} uses user and item agents to simulate user interactions across domains. To address the problem of limited cross-domain interactions for non-overlapping users, LLMCDSR~\cite{ref39} uses LLMs to predict unobserved cross-domain pseudo-interactions from single-domain interaction records. These studies motivate complementary questions about attribution: whether an observed gain depends on correct cross-domain semantic correspondences, individual user matching, or other effects of auxiliary training. We examine these dependencies through targeted controls in long-tail recommendation, without treating them as an exhaustive decomposition of transfer mechanisms.

\subsection{Rigorous Evaluation and Reproducibility}

Reliable model comparison requires attention to baseline selection, data splitting, hyperparameter tuning, and ranking evaluation. Ferrari Dacrema et al.~\cite{ferraridacrema2019progress} re-evaluate neural top-$N$ recommendation methods and show that simple, well-tuned baselines can outperform most of the reproduced methods on some datasets. Ji et al.~\cite{ref41} show that temporal leakage can change both metric values and model rankings. Petrov and Macdonald~\cite{ref42} demonstrate the importance of sufficient training in a replication study of BERT4Rec. Krichene and Rendle~\cite{ref43} show that sampled ranking metrics need not preserve relative model rankings, even in expectation. Related benchmarking work on heterogeneous graph neural networks~\cite{ref40} also illustrates the value of standardized splits and preprocessing. Our study applies these concerns to the attribution of gains in LLM-enhanced cross-domain recommendation. We use the random split for the main experiments and a chronological split on Dataset~1 as a robustness check. Within each evaluation setting, we compare models on matched sampled candidate sets. The resulting comparisons apply to ranking within those candidate sets.

\section{Experimental Framework}\label{sec:framework}

Our comparisons separate three issues: the size of the additional gain over a suitable single-domain baseline, its dependence on particular cross-domain information, and its sensitivity to evaluation and implementation. We first define the diagnostic controls, then describe the representations, data protocols, and baselines used to implement these comparisons. The item and user channels are controlled experimental constructions; the mixed-sequence channel uses LLM4CDSR~\cite{ref17} as a representative existing architecture. The implementation code for all diagnostic experiments is publicly available at:
https://github.com/jasminerain19/llms4c.

\subsection{Diagnostic Questions and Controls}\label{sec:diagnostic-controls}

The basic single-domain baseline is described in Section~\ref{sec:baseline-models}. We compare cross-domain models with this baseline and with their target-only variants. The former measures the combined effect of changing the architecture and using source data; the latter more directly probes the added value of source-domain supervision within a corresponding architecture. The exact intervention is specified for each variant, since disabling only the source user branch differs from removing all source training data.

\begin{table}[!htb]
\centering
\caption{Diagnostic controls and the dependencies they examine. A small or nonsignificant difference is not, by itself, proof that a mechanism is absent.}
\label{tab:diagnostic-controls}
\small
\setlength{\tabcolsep}{4pt}
\begin{tabular}{@{}p{0.22\linewidth}p{0.34\linewidth}p{0.37\linewidth}@{}}
\toprule
Control & Intervention and question & Limit of interpretation \\
\midrule
Identity permutation & Mismatch source and target users; does correct matching improve performance? & Does not remove all population-level source information or parameter sharing. \\[3pt]
Semantic permutation & Reassign source item embeddings to item IDs; does the correct semantic correspondence matter? & Preserves auxiliary samples and some embedding structure; may also introduce corrupted inputs. \\[3pt]
Source removal at inference & Keep trained parameters fixed and remove source inputs; are these inputs useful for prediction? & Does not undo information learned from source data during training. \\[3pt]
Auxiliary-only source training & Remove mixed source inputs from target sequences while retaining auxiliary source training. & Separates sequence mixing from auxiliary training, not transfer from all other mechanisms. \\[3pt]
Regularization replacement & Compare with a target-domain control using weight decay or $L_2$ regularization. & Similar performance does not identify a shared mechanism or establish equivalence. \\
\bottomrule
\end{tabular}
\end{table}

Underlying LLM item embeddings are kept fixed across the corresponding controls. Trainable adapters, user embeddings, and sequence models are then fitted under each intervention. Adding these components changes capacity and optimization as well as access to information. We therefore interpret their gains through the specified comparisons rather than assigning every non-transfer explanation to regularization.

\subsection{Item Prompt Construction}\label{sec:item-prompt}

To enable the LLM to understand items at the semantic level, we construct structured prompts based on item titles and descriptions. Each prompt consists of two parts: the item title and the item description. For item $i$, the prompt can be written as follows:

\begin{equation*}
\operatorname{Prompt}_i=\left[\begin{array}{l}\texttt{item title: \{title\}}\\ \texttt{item description: \{description\}}\end{array}\right].
\end{equation*}

We extract the final-layer hidden states from the open-source LLM Qwen2.5-7B-Instruct and apply mean pooling over the sequence followed by $L_2$ normalization to obtain item semantic embeddings with the same dimension. To avoid repeated online LLM inference, we precompute and cache the LLM semantic embeddings of all items. The original LLM semantic vectors are kept frozen and do not receive gradient updates during subsequent training~\cite{ref02}.

\subsection{Implementation of the Item-Side Cross-Domain Channel}\label{sec:item-channel}

The item-channel experiment asks whether source-domain supervision helps learn a mapping from fixed LLM embeddings to representations useful for target-domain recommendation. Following Recommendation Adaptation Training (RAT)~\cite{ref01}, we use trainable adapters to reduce dimension and adapt semantic features. A common principal component analysis (PCA) transformation is fitted to the concatenated source- and target-item embeddings, so both domains use the same coordinates. This common projection does not imply that their distributions are aligned or that transfer occurs. The transformation is written as follows:

\begin{equation*}
\left[
\mathbf e_{\mathrm{source}}^{\mathrm{LLM}},
\mathbf e_{\mathrm{target}}^{\mathrm{LLM}}
\right]
\xrightarrow{\mathrm{PCA}}
\left[
\overline{\mathbf e_{\mathrm{source}}^{\mathrm{LLM}}},
\overline{\mathbf e_{\mathrm{target}}^{\mathrm{LLM}}}
\right].
\end{equation*}

Here, $\overline{\mathbf e_{\mathrm{source}}^{\mathrm{LLM}}},\overline{\mathbf e_{\mathrm{target}}^{\mathrm{LLM}}}\in\mathbb R^{d_m}$ are the reduced source- and target-domain LLM embeddings, where $d_m$ is the intermediate dimension. Based on these embeddings, we design a cross-domain dual-branch adapter network to generate the final item embeddings. The network includes a shared adapter and domain-specific adapters. The shared adapter receives item embeddings from both the source and target domains, while each domain-specific adapter receives only the item embeddings from its corresponding domain:

\begin{equation}
\begin{aligned}
\mathbf e_{\mathrm{source}}^{\mathrm{share}}
&= W_2\left(W_1\overline{\mathbf e_{\mathrm{source}}^{\mathrm{LLM}}}+b_1\right)+b_2,\\
\mathbf e_{\mathrm{target}}^{\mathrm{share}}
&= W_2\left(W_1\overline{\mathbf e_{\mathrm{target}}^{\mathrm{LLM}}}+b_1\right)+b_2,\\
\mathbf e_{\mathrm{source}}^{\mathrm{specific}}
&= W_4\left(W_3\overline{\mathbf e_{\mathrm{source}}^{\mathrm{LLM}}}+b_3\right)+b_4,\\
\mathbf e_{\mathrm{target}}^{\mathrm{specific}}
&= W_6\left(W_5\overline{\mathbf e_{\mathrm{target}}^{\mathrm{LLM}}}+b_5\right)+b_6.
\end{aligned}
\label{eq:adapters}
\end{equation}

Here, $W_1\in\mathbb R^{(d_m/2)\times d_m}$, $W_2\in\mathbb R^{d\times(d_m/2)}$, $b_1\in\mathbb R^{(d_m/2)\times1}$, and $b_2\in\mathbb R^{d\times1}$ are the parameters of the two-layer shared adapter. $W_3\in\mathbb R^{(d_m/2)\times d_m}$, $W_4\in\mathbb R^{d\times(d_m/2)}$, $b_3\in\mathbb R^{(d_m/2)\times1}$, and $b_4\in\mathbb R^{d\times1}$ are the parameters of the two-layer source-domain-specific adapter. $W_5\in\mathbb R^{(d_m/2)\times d_m}$, $W_6\in\mathbb R^{d\times(d_m/2)}$, $b_5\in\mathbb R^{(d_m/2)\times1}$, and $b_6\in\mathbb R^{d\times1}$ are the parameters of the two-layer target-domain-specific adapter. To adaptively combine shared and domain-specific item features, we introduce an independent gating network that dynamically weights the outputs of the two branches:

\begin{equation}
\begin{aligned}
g_{\mathrm{source}}
&= \operatorname{MLP}\left(\overline{\mathbf e_{\mathrm{source}}^{\mathrm{LLM}}}\right),\\
g_{\mathrm{target}}
&= \operatorname{MLP}\left(\overline{\mathbf e_{\mathrm{target}}^{\mathrm{LLM}}}\right),\\
\mathbf e_{\mathrm{source}}
&= (1-g_{\mathrm{source}})\mathbf e_{\mathrm{source}}^{\mathrm{share}}
+g_{\mathrm{source}}\mathbf e_{\mathrm{source}}^{\mathrm{specific}},\\
\mathbf e_{\mathrm{target}}
&= (1-g_{\mathrm{target}})\mathbf e_{\mathrm{target}}^{\mathrm{share}}
+g_{\mathrm{target}}\mathbf e_{\mathrm{target}}^{\mathrm{specific}}.
\end{aligned}
\label{eq:gate}
\end{equation}

Here, MLP denotes a multilayer perceptron with two layers, and $g_{\mathrm{source}}\in\mathbb R$ and $g_{\mathrm{target}}\in\mathbb R$ are the gating weights for the source and target domains, respectively. Through these transformations, we obtain source- and target-domain LLM item embeddings adapted to cross-domain recommendation. These optimized item semantic embeddings are then fed separately into independent SRS backbones for parallel sequence modeling in the two domains.

\subsection{Implementation of the User-Side Cross-Domain Channel}\label{sec:user-channel}

The user-channel experiment asks whether sharing user ID embeddings across domains adds value beyond fitting user-specific parameters in the target domain alone. For overlapping users, we add a shared user embedding to the sequence representation produced by each domain's sequential recommender system (SRS) backbone. For other users, we add a zero vector. Shared parameters permit source and target losses to update the same user embedding, but their usefulness must be assessed against target-only fitting and identity-permutation controls. This construction is written as follows:

\begin{equation}
\begin{aligned}
\mathbf u_{\mathrm{target}}
&=\mathbf u_{\mathrm{srs\_target}}+\mathbf u_{\mathrm{share}},\\
\mathbf u_{\mathrm{source}}
&=\mathbf u_{\mathrm{srs\_source}}+\mathbf u_{\mathrm{share}}.
\end{aligned}
\label{eq:user-embeddings}
\end{equation}

Here, $\mathbf u_{\mathrm{srs\_target}}\in\mathbb R^d$ and $\mathbf u_{\mathrm{srs\_source}}\in\mathbb R^d$ are the user sequence representations produced by the SRS backbones in the target and source domains, respectively. For an overlapping user $u$, $\mathbf u_{\mathrm{share}}$ is obtained from the shared user embedding layer; otherwise, $\mathbf u_{\mathrm{share}}=\mathbf 0$. The resulting user representations serve as the final user embeddings for computing the binary cross-entropy (BCE) loss of the recommendation task.

\subsection{Joint Implementation of the Item-Side and User-Side Channels}\label{sec:joint}

The joint item--user model combines the item adapters and shared user embeddings. Its purpose in this study is to test whether a gain from adding both channels depends on source supervision or correct user matching. The recommendation losses in the two domains jointly update the relevant adapters, user embeddings, and sequence models:

\begin{equation}
L_{\mathrm{SRS}}=L_{\mathrm{target\_srs}}+\lambda_{\mathrm{src}}L_{\mathrm{source\_srs}}.
\label{eq:srs-loss}
\end{equation}

Here, $L_{\mathrm{target\_srs}}$ is the target-domain BCE loss, $L_{\mathrm{source\_srs}}$ is the source-domain BCE loss, and $\lambda_{\mathrm{src}}$ is a hyperparameter.

Because target-domain interactions are sparse, optimizing a limited number of trainable parameters using only a small number of behavioral samples can easily lead to representation collapse and overfitting. We therefore introduce an in-batch contrastive loss~\cite{ref01} and construct a bidirectional in-batch contrastive loss $L_{\mathrm{target\_align}}$ in the target domain between collaborative embeddings from a traditional SRS and LLM item semantic embeddings. Based on the results of preliminary experiments and model design considerations, we apply this contrastive alignment loss only to the target domain and do not impose an alignment constraint on the source domain. Finally, we add the target-domain in-batch contrastive loss to the joint BCE loss to obtain the total loss:

\begin{equation}
L=L_{\mathrm{SRS}}+\alpha L_{\mathrm{target\_align}}.
\label{eq:total-loss}
\end{equation}

Here, $\alpha$ is a hyperparameter.

\subsection{Data and Evaluation Protocol}\label{sec:evaluation}

\subsubsection{Data}\label{sec:data}

We use review records and item metadata from Amazon Review Data (2018)~\cite{ref18} to construct three domain pairs: (1) Movies and TV $\rightarrow$ CDs and Vinyl, (2) Video Games $\rightarrow$ CDs and Vinyl, and (3) Video Games $\rightarrow$ Electronics. We refer to these as Datasets 1--3. They are three tasks from one data source, rather than independent validations across platforms. We distinguish a chronological evaluation available for Dataset 1 from the more extensive random-split diagnostics available for all three tasks.

Data preprocessing is performed as follows:
\begin{enumerate}

\item We remove items for which both the title and description are missing. For duplicate user--item interaction records within the same domain, only the record with the latest timestamp is retained.

\item Target-domain users are restricted to those in the initial source-domain user set, while source-domain users are not restricted to overlapping users. Sampling strategies differ across the three tasks. For Tasks 2 and 3, we retain all interactions. For Task 1, which has a large dataset, we randomly sample 20\% of target-domain users. We first retain these overlapping users in the source domain and then sample additional users from the remaining source-domain users until the total number of source-domain users reaches 10\% of the original number of source-domain users.

\item We apply 5-core filtering separately to the source and target domains by alternately removing users and items with fewer than five interactions until no further users or items are removed or a maximum of 10 iterations is reached.

\item Interactions with ratings of 4 or higher are labeled as positive feedback, while the remaining interactions are retained as negative feedback. Only positive feedback is used to construct historical interaction sequences.

\item We rank items in the preprocessed target-domain catalog by popularity and define the bottom 80\% as long-tail items~\cite{ref19}. This catalog-based definition determines the evaluation population; it should not be interpreted as a training-period cold-start definition.

\item For the main experiments under the random split, we assign all popular-item interactions to the training set. Following the split proportions in CoRAL~\cite{ref19}, we randomly assign long-tail interactions to the training (70\%), validation (15\%), and test (15\%) sets. Each input history contains only interactions strictly before its target timestamp, although the training set can contain later interactions. In Dataset~1, 85.9\% of test samples have a training interaction from the same user after the target timestamp. Each cross-domain model and its corresponding target-only control use the same target-domain data split and the same evaluation candidates, so the two models are compared under the same evaluation conditions. We interpret the absolute scores only as offline results under this split. Section~\ref{sec:chronological-evidence} presents a robustness check using a chronological split on Dataset~1.

\item In the random-split experiments, source-domain interactions after a user's earliest target-domain validation or test interaction are removed. Among Dataset 1 test samples from overlapping users, the median number of available source items is 3, with quartiles 1 and 8. This group includes 69 samples with no available source items. The cutoff occurs, on average, within the first 30\% of the user's target-domain timeline. This filtering step limits the use of future source-domain information for each user. We examine sensitivity to source-history availability in Section~\ref{sec:transfer-subgroups}.

\item After preprocessing and before splitting the data into training, validation, and test sets, we group target-domain items by their total interaction counts, including both positive and negative feedback. The bins are 1--4, 5--9, 10--19, and at least 20 interactions. Group~1 contains items with 5--9 interactions, and Group~2 contains items with 10--19 interactions. The 1--4 bin is empty after 5-core filtering. We apply this filter before splitting the data and constructing positive-feedback histories, so a retained item can have fewer than five positive interactions in the training set.

\item The random seed for data preprocessing and splitting the data into training, validation, and test sets is fixed at 42.

\end{enumerate}

\paragraph{Chronological evaluation.}
For Dataset 1, global cutoffs $t_1$ and $t_2$ are the 70\% and 85\% quantiles of the long-tail target-interaction timestamps. Target training interactions occur before $t_1$, validation targets lie between $t_1$ and $t_2$, and test targets occur after $t_2$. Source training records are also restricted to times before $t_1$ and, for each user, before their earliest target validation or test interaction. Later source and popular-item interactions may enter an evaluation history only before its prediction target. The implementation and full results are described in Appendix~\ref{app:chronological-split}. This protocol separates training from later prediction targets, but does not by itself audit temporal availability of metadata or the full-catalog preprocessing decisions.

The statistics of the preprocessed datasets are shown in Table~\ref{tab:dataset-stats}.

\begin{table}[H]
\centering
\caption{Dataset Statistics}
\label{tab:dataset-stats}
\scriptsize
\setlength{\tabcolsep}{3pt}
\resizebox{\linewidth}{!}{%
\begin{tabular}{lrrrrrrr}
\toprule
Task & Domain & Users & Items & Interactions & Interactions/user & Overlapping users & Overlap rate \\ \midrule
Movie\&CD & Source & 22860 & 15332 & 263073 & 11.51 & 1002 & 4.38\% \\
Movie\&CD & Target & 1581 & 2762 & 23490 & 14.86 & 1002 & 63.38\% \\
Video\&CD & Source & 46825 & 16269 & 406807 & 8.69 & 937 & 2.00\% \\
Video\&CD & Target & 1467 & 2594 & 24222 & 16.51 & 937 & 63.87\% \\
Video\&Electronics & Source & 43737 & 16254 & 355045 & 8.12 & 10979 & 25.10\% \\
Video\&Electronics & Target & 16263 & 15186 & 222240 & 13.67 & 10979 & 67.51\% \\
\bottomrule
\end{tabular}
}
\end{table}

\subsubsection{Evaluation Protocol}\label{sec:protocol}

\textbf{Evaluation metrics.} We use Recall@10 and NDCG@10 to measure top-10 hits and the ranking of target items, respectively~\cite{ref03}. Recall@10 measures the proportion of positive test samples for which the target item is ranked among the top 10 candidates. NDCG@10 further accounts for the position of the positive target item within the top 10, assigning a higher score when the item is ranked closer to the top~\cite{jarvelin2002cumulated,burges2005learning}:

\begin{align*}
\mathrm{Recall@10}
&=\frac{1}{|\mathcal Q|}
\sum_{q\in\mathcal Q}\mathbb I(r_q\leq 10),
\\
\mathrm{NDCG@10}
&=\frac{1}{|\mathcal Q|}
\sum_{q\in\mathcal Q}
\frac{\mathbb I(r_q\leq 10)}{\log_2(r_q+1)}.
\end{align*}

Here, $\mathcal Q$ is the set of positive test samples and $|\mathcal Q|$ is the number of samples. The sample index is $q$, $r_q$ is the rank of the positive target item among 100 candidate items for sample $q$, and $\mathbb I$ denotes the indicator function.

Throughout the results tables, ``With source'' and ``Without source'' refer to evaluation samples with and without available source-domain interaction histories, respectively.

\textbf{Evaluation candidates.} We use fixed candidate sets for comparison across models and training seeds. Each set contains the positive target item and 99 negatives. Random negatives are the default, and popularity-matched negatives are used for the Dataset 1 robustness checks in Section~\ref{sec:robustness-checks}.

\textbf{Random negatives.} The 99 negatives are sampled without replacement from the corresponding domain's item pool, excluding items with which the user has previously interacted. The negative sets generated with seed 42 are reused across all models and training seeds.

\textbf{Popularity-matched negatives.} Item popularity is measured by the interaction count in the training set. Negatives are drawn first from the bucket of items with the same count as the positive item. If that bucket contains too few candidates, the random-split evaluation expands to neighboring buckets in order of increasing count difference ($\pm 1$, $\pm 2$, $\pm 3$, and so on). Under the chronological split, the expansion covers items with one fewer or one more interaction. Items with no training interactions are assigned to the one-interaction bucket.

\textbf{Training negatives.} We use dynamic negative sampling during training. Each positive interaction is paired with one negative item for model parameter updates.

\textbf{Uncertainty and interpretation.} We use a paired user-cluster bootstrap with 10,000 replicates. In each round, we sample training seeds with replacement, retaining the original number of seeds for each model. We then sample users with replacement, drawing as many users as there are distinct users in the paired test set. Both models use the same user draws. Each draw contributes all paired test interactions for that user, so the number of interactions may vary across rounds. We calculate the mean difference across the resampled interactions. The 2.5th and 97.5th percentiles of these mean differences form the marginal 95\% confidence interval. Where indicated in the results tables, we apply Holm correction to the two-sided $p$-values for multiple comparisons~\cite{holm1979sequential}. A marginal interval can exclude zero even when the Holm-adjusted $p$-value exceeds 0.05. Appendix~\ref{app:bootstrap-procedure} gives the full procedure.

A nonsignificant difference does not establish equality, non-inferiority, or the absence of a meaningful transfer effect. Such claims require a substantively justified margin and an appropriate equivalence or non-inferiority analysis. We accordingly define an importance threshold per comparison: \(\delta_{5}=0.05\) and \(\delta_{10}=0.10\). A relative gain is labeled \emph{noticeable} once it reaches \(\delta_{5}\), and \emph{material} once it reaches \(\delta_{10}\) ~\cite{ref46}. The relative difference is computed as the difference divided by the mean score of the second model in the comparison, e.g., the single-domain counterpart or SASRec. Within the Bootstrap interval framework, this is equivalent to comparing the interval bounds against \(\delta\) multiplied by the mean score of the comparator. For a paired confidence interval, a lower bound above \(\delta_{10}\) establishes a material gain, and a lower bound above \(\delta_{5}\) establishes a noticeable gain; an upper bound below \(\delta_{5}\) excludes a noticeable gain, and an upper bound below \(\delta_{10}\) excludes a material gain; an interval that straddles the corresponding threshold leaves the evidence insufficient, while an outcome is marked equivalent when both interval bounds fall within \(\pm \delta_5\) times the comparator’s mean ~\cite{ref47}. All paired differences are the first model's score minus the second model's score. Differences in tables and confidence interval bounds use the $[0,1]$ score scale. Absolute changes in the text are reported in percentage points, and relative changes are reported as percentages.

\textbf{Training-free baselines.} We use three training-free baselines that share the same test samples and candidate sets as the models. Random assigns the same score to every candidate. Pop scores each item by its raw interaction count in the training set, giving higher scores to items with more interactions. InvPop uses the reciprocal of the interaction count to score each item, giving priority to less popular items with fewer interactions. For Random, Pop, and InvPop, we assume that items with the same score are ordered uniformly at random and compute the expected values of Recall@10 and NDCG@10 under this ordering.

\textbf{Single-domain variants of the same models.} Variants of the same models that are trained without source recommendation supervision and evaluated on target-domain data only, while retaining an identical backbone. These include target-only training and the LLM-SA-Adapter (\(\lambda_\text{src}=0\)), which disables the source-domain training loss.

\subsection{Baselines}

\subsubsection{Baseline Models}\label{sec:baseline-models}

We select the following four baselines to compare the contributions of LLM item semantics, cross-domain user information, and mixed behavior sequences.

\textbf{SASRec}~\cite{ref04} : a classic sequential recommendation model based on self-attention. It was the first to introduce causal self-attention from the Transformer architecture into recommendation. It can effectively model users' historical behavior sequences and capture their long-term preference patterns.

\textbf{LLM-SASRec (LLM-SA).} This baseline is a simplified implementation based on LLMEmb~\cite{ref01}. It adapts LLM item semantic embeddings through trainable adapters and a collaborative alignment loss. It is the basic single-domain LLM-enhanced comparator; differences from SASRec also include adaptation and training components, so they do not isolate the causal effect of semantic information alone.

\textbf{LLM-ESR}~\cite{ref02} : an LLM-enhanced sequential recommendation method that integrates item semantic information and collaborative signals through dual-view modeling. It also uses retrieval-augmented self-distillation to improve user preference representations and address poor recommendations for long-tail users and items.

\textbf{LLM4CDSR}~\cite{ref17} : an LLM-enhanced cross-domain sequential recommendation method. It models cross-domain item relationships and user preferences through a unified LLM representation module and a hierarchical LLM profile module to alleviate dependence on overlapping users and the difficulty of complex interest transfer.

The joint item--user model described in Section~\ref{sec:joint} is LLM-SASRec4CDR (LLM-S4C).

\subsubsection{Comparison Definitions}\label{sec:comparison-definitions}

The five control types are defined in Table~\ref{tab:diagnostic-controls}. For the user channel, LLM-SA-UserOnly adds user embeddings trained across domains, LLM-SA-TargetOnly trains that user module only in the target domain, and LLM-SA-RandUser enables a target-only module for a randomly selected subset of users. LLM-S4C-TargetOnly disables source updates to the shared user module while retaining the other branches; LLM-S4C-Target-WD additionally applies weight decay to that target user module. These interventions should not be read as removal of every source-related component. By contrast, LLM4CDSR-TargetOnly removes source interactions from both training and evaluation. For the item channel, setting $\lambda_{\mathrm{src}}=0$ removes source recommendation supervision while preserving the adapter structure and the existing semantic preprocessing.

\subsubsection{Parameter Settings}

LLM-based models use Qwen2.5-7B-Instruct. We use Adam with an initial learning rate of $10^{-3}$. The epoch-based training configuration uses a maximum of 100 epochs and an early-stopping patience of 20 epochs. For the step-based LLM4CDSR-TargetOnly runs, we match the maximum number of training steps and the early-stopping settings used for the corresponding dataset. Section~\ref{sec:implementation-sensitivity} compares the step-based configuration with the 100-epoch configuration. LLM-ESR uses batch size 128 and embedding dimension 64; the other main configurations use batch size 512 and dimension 128. LLM-S4C uses temperature 2, target alignment weight $\alpha=0.01$, and source loss weight $\lambda_{\mathrm{src}}=0.5$. LLM4CDSR uses temperature 1; LLM-ESR uses 10 similar users with item embedding contrastive regularization disabled. The user and item contrastive alignment coefficients are set to 0.1 for LLM4CDSR and LLM-ESR. We use grid search on the Dataset~1 validation set with three training seeds to select the weight decay coefficient and the source-domain loss weight. Weight decay coefficients of $10^{-3}$, $10^{-4}$, and $10^{-5}$ are evaluated, and $10^{-4}$ is selected based on validation performance. With weight decay fixed at this value, the search evaluates $\lambda_{\mathrm{src}}$ values of 0.3, 0.5, and 1.0 and selects 0.5 based on validation performance. The main LLM-S4C experiments use $\lambda_{\mathrm{src}}=0.5$ on all three datasets. Section~\ref{sec:hyperparameter-sensitivity} presents the grid search results.

\section{Experiments}\label{sec:experiments}

We first present the main results under the random split across the three datasets, then use the diagnostic controls to examine the sources of the observed gains. Next, we report two robustness checks on Dataset~1, one using popularity-matched negatives and the other using a chronological split. We then analyze sensitivity to implementation choices, hyperparameters, and available histories. The detailed result tables appear alongside the corresponding analyses and in the appendices. The main text emphasizes the comparisons needed to answer the three research questions.

\subsection{How Large Are the Random-Split Increments?}\label{sec:random-increments}

Table~\ref{tab:compact-main} summarizes the main Recall@10 means under the random split. Across the three domain pairs, LLM-SA outperforms SASRec, but source-domain models do not consistently improve on LLM-SA or their corresponding target-only controls.

\begin{table}[!htb]
\centering
\caption{Recall@10 means under the random split. Full metrics, dispersion summaries, and seed counts appear in Tables~\ref{tab:overall-1}--\ref{tab:overall-3} and~\ref{tab:mix-1}--\ref{tab:mix-3}. The LLM-SA-TargetOnly and LLM4CDSR-TargetOnly variants disable different components, as specified in Section~\ref{sec:comparison-definitions}.}
\label{tab:compact-main}
\small
\begin{tabular}{lrrr}
\toprule
Model & Dataset 1 & Dataset 2 & Dataset 3 \\
\midrule
SASRec & 0.2762 & 0.2636 & 0.2259 \\
LLM-SA & 0.3547 & 0.3675 & 0.3124 \\
LLM-SA-TargetOnly & 0.3814 & 0.3915 & 0.2909 \\
LLM-S4C & 0.3847 & 0.3906 & 0.2803 \\
LLM4CDSR-TargetOnly & 0.3855 & 0.4110 & 0.2921 \\
LLM4CDSR & 0.3966 & 0.3867 & 0.2886 \\
\bottomrule
\end{tabular}
\end{table}

\begingroup
\setlength{\emergencystretch}{1em}
On Dataset 1, the LLM4CDSR gain over LLM-SA is 4.19 percentage points, while the gain over LLM4CDSR-TargetOnly is 1.11 percentage points, with interval $[-0.0046,\,0.0264]$. On Dataset 2, the latter difference is $-2.43$ percentage points, with interval $[-0.0434,\,-0.0050]$; the Recall@10 test is not significant after Holm correction ($p=0.1728$), while the NDCG@10 comparison remains significant ($p=0.0096$). On Dataset 3, the Recall@10 interval is $[-0.0110,\,0.0041]$. The basic-baseline gain and the source-supervision increment therefore answer different questions. Similar target-only point estimates in these experiments are evidence for the importance of baseline choice, not a demonstration that every cross-domain gain has been reproduced.

For LLM-S4C minus LLM-SA-TargetOnly, the Recall@10 confidence intervals on Datasets 1--3 are $[-0.0139,\,0.0199]$, $[-0.0175,\,0.0152]$, and $[-0.0188,\,-0.0025]$, respectively. On Dataset~3, the marginal interval excludes zero. The Holm-adjusted Recall@10 $p$-value is 0.1179, which is above the significance threshold. Because this comparison changes both the item architecture and source supervision, it is less specific than removing source data within an otherwise matched model. Across these comparisons, we observe no consistent positive gain in Recall@10.

\par\endgroup

\begin{table}[H]
\centering
\caption{Dataset 1: Overall Experimental Results}
\label{tab:overall-1}
\scriptsize
\setlength{\tabcolsep}{3pt}
\resizebox{\linewidth}{!}{%
\begin{tabular}{lrrrrrrrrrrrr}
\toprule
Model & Recall@10 & \shortstack[r]{Holm-adjusted\\$p$-value} & NDCG@10 & \shortstack[r]{Holm-adjusted\\$p$-value} & \shortstack[r]{Group 1\\Recall@10} & \shortstack[r]{Group 1\\NDCG@10} & \shortstack[r]{Group 2\\Recall@10} & \shortstack[r]{Group 2\\NDCG@10} & \shortstack[r]{With source\\Recall@10} & \shortstack[r]{With source\\NDCG@10} & \shortstack[r]{Without source\\Recall@10} & \shortstack[r]{Without source\\NDCG@10} \\
\midrule
Pop & 0.0000 & \textemdash{} & 0.0000 & \textemdash{} & 0.0000 & 0.0000 & 0.0000 & 0.0000 & 0.0000 & 0.0000 & 0.0000 & 0.0000 \\
Random & 0.1000 & \textemdash{} & 0.0454 & \textemdash{} & 0.1000 & 0.0454 & 0.1000 & 0.0454 & 0.1000 & 0.0454 & 0.1000 & 0.0454 \\
InvPop & 0.1915 & \textemdash{} & 0.0927 & \textemdash{} & 0.2116 & 0.1029 & 0.0244 & 0.0080 & 0.1939 & 0.0944 & 0.1888 & 0.0907 \\
LLM-S4C & 0.3847 $\pm$ 0.0128\textsuperscript{*} & 0.0112 & 0.2036 $\pm$ 0.0056\textsuperscript{*} & 0.0010 & 0.3746 $\pm$ 0.0133 & 0.1982 $\pm$ 0.0066 & 0.4687 $\pm$ 0.0234 & 0.2486 $\pm$ 0.0138 & 0.3632 $\pm$ 0.0127 & 0.1989 $\pm$ 0.0061 & 0.4101 $\pm$ 0.0159 & 0.2092 $\pm$ 0.0075 \\
LLM-SA & 0.3547 $\pm$ 0.0071 & \textemdash{} & 0.1754 $\pm$ 0.0061 & \textemdash{} & 0.3465 $\pm$ 0.0065 & 0.1714 $\pm$ 0.0050 & 0.4233 $\pm$ 0.0225 & 0.2080 $\pm$ 0.0185 & 0.3356 $\pm$ 0.0104 & 0.1670 $\pm$ 0.0090 & 0.3773 $\pm$ 0.0160 & 0.1852 $\pm$ 0.0077 \\
LLM-SA-Adapter & 0.3749 $\pm$ 0.0095 & 0.0526 & 0.1885 $\pm$ 0.0091 & 0.0714 & 0.3668 $\pm$ 0.0105 & 0.1841 $\pm$ 0.0095 & 0.4417 $\pm$ 0.0194 & 0.2250 $\pm$ 0.0086 & 0.3492 $\pm$ 0.0076 & 0.1760 $\pm$ 0.0089 & 0.4052 $\pm$ 0.0149 & 0.2032 $\pm$ 0.0136 \\
LLM-SA-TargetOnly & 0.3814 $\pm$ 0.0113\textsuperscript{*} & 0.0392 & 0.2007 $\pm$ 0.0094\textsuperscript{*} & 0.0020 & 0.3732 $\pm$ 0.0128 & 0.1972 $\pm$ 0.0099 & 0.4503 $\pm$ 0.0232 & 0.2303 $\pm$ 0.0097 & 0.3606 $\pm$ 0.0188 & 0.1957 $\pm$ 0.0095 & 0.4060 $\pm$ 0.0171 & 0.2066 $\pm$ 0.0122 \\
LLM-S4C-ShufUser & 0.3797 $\pm$ 0.0089\textsuperscript{*} & 0.0348 & 0.2047 $\pm$ 0.0059\textsuperscript{*} & 0.0010 & 0.3706 $\pm$ 0.0102 & 0.1992 $\pm$ 0.0063 & 0.4558 $\pm$ 0.0209 & 0.2503 $\pm$ 0.0152 & 0.3596 $\pm$ 0.0097 & 0.1985 $\pm$ 0.0048 & 0.4035 $\pm$ 0.0109 & 0.2120 $\pm$ 0.0078 \\
LLM-S4C-TargetOnly & 0.3795 $\pm$ 0.0100\textsuperscript{*} & 0.0348 & 0.2004 $\pm$ 0.0077\textsuperscript{*} & 0.0010 & 0.3708 $\pm$ 0.0109 & 0.1952 $\pm$ 0.0085 & 0.4515 $\pm$ 0.0267 & 0.2436 $\pm$ 0.0134 & 0.3572 $\pm$ 0.0119 & 0.1958 $\pm$ 0.0064 & 0.4057 $\pm$ 0.0200 & 0.2058 $\pm$ 0.0115 \\
LLM-S4C-Target-WD & 0.3839 $\pm$ 0.0104\textsuperscript{*} & 0.0112 & 0.1995 $\pm$ 0.0050\textsuperscript{*} & 0.0014 & 0.3769 $\pm$ 0.0109 & 0.1956 $\pm$ 0.0049 & 0.4417 $\pm$ 0.0205 & 0.2313 $\pm$ 0.0136 & 0.3651 $\pm$ 0.0147 & 0.1928 $\pm$ 0.0068 & 0.4060 $\pm$ 0.0121 & 0.2073 $\pm$ 0.0063 \\
SASRec & 0.2762 $\pm$ 0.0068\textsuperscript{*} & 0.0010 & 0.1531 $\pm$ 0.0035\textsuperscript{*} & 0.0162 & 0.2646 $\pm$ 0.0071 & 0.1493 $\pm$ 0.0043 & 0.3730 $\pm$ 0.0186 & 0.1842 $\pm$ 0.0053 & 0.2576 $\pm$ 0.0119 & 0.1417 $\pm$ 0.0035 & 0.2983 $\pm$ 0.0092 & 0.1665 $\pm$ 0.0057 \\
LLM-ESR & 0.3585 $\pm$ 0.0099 & 0.7610 & 0.1809 $\pm$ 0.0076 & 0.4766 & 0.3501 $\pm$ 0.0131 & 0.1770 $\pm$ 0.0083 & 0.4282 $\pm$ 0.0181 & 0.2129 $\pm$ 0.0114 & 0.3509 $\pm$ 0.0115 & 0.1777 $\pm$ 0.0093 & 0.3675 $\pm$ 0.0104 & 0.1846 $\pm$ 0.0087 \\
LLM4CDSR & 0.3966 $\pm$ 0.0071\textsuperscript{*} & 0.0045 & 0.2105 $\pm$ 0.0078\textsuperscript{*} & 0.0014 & 0.3869 $\pm$ 0.0100 & 0.2050 $\pm$ 0.0068 & 0.4773 $\pm$ 0.0272 & 0.2560 $\pm$ 0.0204 & 0.3832 $\pm$ 0.0078 & 0.2062 $\pm$ 0.0068 & 0.4124 $\pm$ 0.0095 & 0.2155 $\pm$ 0.0096 \\
\bottomrule
\end{tabular}
}
\par\smallskip\noindent{\footnotesize\textit{Note.} Results for LLM-S4C, LLM-S4C-ShufUser, LLM-S4C-TargetOnly, and LLM-S4C-Target-WD are averaged over 10 random seeds. Results for the other baselines are averaged over five random seeds. An asterisk indicates a statistically significant difference from LLM-SA after Holm correction for multiple comparisons ($p<0.05$). A dash indicates that no adjusted $p$-value is reported.}\par
\end{table}

\begin{table}[H]
\centering
\caption{Dataset 2: Overall Experimental Results}
\label{tab:overall-2}
\scriptsize
\setlength{\tabcolsep}{3pt}
\resizebox{\linewidth}{!}{%
\begin{tabular}{lrrrrrrrrrrrr}
\toprule
Model & Recall@10 & \shortstack[r]{Holm-adjusted\\$p$-value} & NDCG@10 & \shortstack[r]{Holm-adjusted\\$p$-value} & \shortstack[r]{Group 1\\Recall@10} & \shortstack[r]{Group 1\\NDCG@10} & \shortstack[r]{Group 2\\Recall@10} & \shortstack[r]{Group 2\\NDCG@10} & \shortstack[r]{With source\\Recall@10} & \shortstack[r]{With source\\NDCG@10} & \shortstack[r]{Without source\\Recall@10} & \shortstack[r]{Without source\\NDCG@10} \\
\midrule
Pop & 0.0000 & \textemdash{} & 0.0000 & \textemdash{} & 0.0000 & 0.0000 & 0.0000 & 0.0000 & 0.0000 & 0.0000 & 0.0000 & 0.0000 \\
Random & 0.1000 & \textemdash{} & 0.0454 & \textemdash{} & 0.1000 & 0.0454 & 0.1000 & 0.0454 & 0.1000 & 0.0454 & 0.1000 & 0.0454 \\
InvPop & 0.1709 & \textemdash{} & 0.0789 & \textemdash{} & 0.2159 & 0.1000 & 0.0077 & 0.0025 & 0.1710 & 0.0773 & 0.1708 & 0.0803 \\
LLM-S4C & 0.3906 $\pm$ 0.0133 & 0.0848 & 0.2009 $\pm$ 0.0100 & 0.2148 & 0.3718 $\pm$ 0.0153 & 0.1851 $\pm$ 0.0101 & 0.4590 $\pm$ 0.0254 & 0.2581 $\pm$ 0.0183 & 0.3765 $\pm$ 0.0170 & 0.2022 $\pm$ 0.0107 & 0.4023 $\pm$ 0.0165 & 0.1998 $\pm$ 0.0108 \\
LLM-SA & 0.3675 $\pm$ 0.0073 & \textemdash{} & 0.1896 $\pm$ 0.0024 & \textemdash{} & 0.3459 $\pm$ 0.0109 & 0.1722 $\pm$ 0.0035 & 0.4460 $\pm$ 0.0087 & 0.2529 $\pm$ 0.0057 & 0.3498 $\pm$ 0.0104 & 0.1852 $\pm$ 0.0081 & 0.3823 $\pm$ 0.0099 & 0.1934 $\pm$ 0.0032 \\
LLM-SA-Adapter & 0.3708 $\pm$ 0.0221 & 1.0000 & 0.1886 $\pm$ 0.0105 & 0.8719 & 0.3538 $\pm$ 0.0227 & 0.1742 $\pm$ 0.0108 & 0.4323 $\pm$ 0.0218 & 0.2407 $\pm$ 0.0145 & 0.3504 $\pm$ 0.0191 & 0.1804 $\pm$ 0.0069 & 0.3877 $\pm$ 0.0253 & 0.1954 $\pm$ 0.0136 \\
LLM-SA-TargetOnly & 0.3915 $\pm$ 0.0092 & 0.1014 & 0.2052 $\pm$ 0.0071 & 0.1048 & 0.3733 $\pm$ 0.0079 & 0.1904 $\pm$ 0.0056 & 0.4578 $\pm$ 0.0197 & 0.2587 $\pm$ 0.0172 & 0.3722 $\pm$ 0.0043 & 0.2011 $\pm$ 0.0035 & 0.4076 $\pm$ 0.0160 & 0.2086 $\pm$ 0.0102 \\
LLM-S4C-ShufUser & 0.3895 $\pm$ 0.0127 & 0.1014 & 0.2021 $\pm$ 0.0089 & 0.1830 & 0.3715 $\pm$ 0.0137 & 0.1867 $\pm$ 0.0084 & 0.4547 $\pm$ 0.0186 & 0.2579 $\pm$ 0.0135 & 0.3731 $\pm$ 0.0143 & 0.2006 $\pm$ 0.0107 & 0.4031 $\pm$ 0.0165 & 0.2033 $\pm$ 0.0096 \\
LLM-S4C-TargetOnly & 0.3924 $\pm$ 0.0118 & 0.0848 & 0.2033 $\pm$ 0.0058 & 0.1048 & 0.3741 $\pm$ 0.0146 & 0.1873 $\pm$ 0.0071 & 0.4587 $\pm$ 0.0169 & 0.2616 $\pm$ 0.0083 & 0.3752 $\pm$ 0.0165 & 0.1994 $\pm$ 0.0094 & 0.4066 $\pm$ 0.0143 & 0.2066 $\pm$ 0.0074 \\
LLM-S4C-Target-WD & 0.3867 $\pm$ 0.0144 & 0.1492 & 0.2007 $\pm$ 0.0086 & 0.1990 & 0.3682 $\pm$ 0.0138 & 0.1850 $\pm$ 0.0087 & 0.4540 $\pm$ 0.0222 & 0.2577 $\pm$ 0.0154 & 0.3799 $\pm$ 0.0120 & 0.2020 $\pm$ 0.0082 & 0.3924 $\pm$ 0.0214 & 0.1996 $\pm$ 0.0123 \\
SASRec & 0.2636 $\pm$ 0.0104\textsuperscript{*} & 0.0009 & 0.1432 $\pm$ 0.0044\textsuperscript{*} & 0.0009 & 0.2308 $\pm$ 0.0068 & 0.1219 $\pm$ 0.0024 & 0.3826 $\pm$ 0.0312 & 0.2203 $\pm$ 0.0142 & 0.2417 $\pm$ 0.0168 & 0.1295 $\pm$ 0.0093 & 0.2818 $\pm$ 0.0093 & 0.1546 $\pm$ 0.0058 \\
LLM-ESR & 0.3709 $\pm$ 0.0067 & 1.0000 & 0.1804 $\pm$ 0.0037 & 0.4521 & 0.3536 $\pm$ 0.0092 & 0.1673 $\pm$ 0.0045 & 0.4336 $\pm$ 0.0136 & 0.2278 $\pm$ 0.0085 & 0.3486 $\pm$ 0.0113 & 0.1735 $\pm$ 0.0054 & 0.3894 $\pm$ 0.0157 & 0.1861 $\pm$ 0.0067 \\
LLM4CDSR & 0.3867 $\pm$ 0.0057 & 0.2649 & 0.1957 $\pm$ 0.0055 & 0.6929 & 0.3752 $\pm$ 0.0037 & 0.1855 $\pm$ 0.0044 & 0.4286 $\pm$ 0.0196 & 0.2327 $\pm$ 0.0103 & 0.3672 $\pm$ 0.0095 & 0.1843 $\pm$ 0.0057 & 0.4030 $\pm$ 0.0066 & 0.2051 $\pm$ 0.0071 \\
\bottomrule
\end{tabular}
}
\par\smallskip\noindent{\footnotesize\textit{Note.} Results for LLM-S4C, LLM-S4C-ShufUser, LLM-S4C-TargetOnly, and LLM-S4C-Target-WD are averaged over 10 random seeds. Results for the other baselines are averaged over five random seeds. An asterisk indicates a statistically significant difference from LLM-SA after Holm correction for multiple comparisons ($p<0.05$). A dash indicates that no adjusted $p$-value is reported.}\par
\end{table}

\begin{table}[H]
\centering
\caption{Dataset 3: Overall Experimental Results}
\label{tab:overall-3}
\scriptsize
\setlength{\tabcolsep}{3pt}
\resizebox{\linewidth}{!}{%
\begin{tabular}{lrrrrrrrrrrrr}
\toprule
Model & Recall@10 & \shortstack[r]{Holm-adjusted\\$p$-value}
& NDCG@10 & \shortstack[r]{Holm-adjusted\\$p$-value}
& \shortstack[r]{Group 1\\Recall@10} & \shortstack[r]{Group 1\\NDCG@10}
& \shortstack[r]{Group 2\\Recall@10} & \shortstack[r]{Group 2\\NDCG@10}
& \shortstack[r]{With source\\Recall@10} & \shortstack[r]{With source\\NDCG@10}
& \shortstack[r]{Without source\\Recall@10} & \shortstack[r]{Without source\\NDCG@10} \\
\midrule
Pop & 0.0000 & \textemdash{} & 0.0000 & \textemdash{} & 0.0000 & 0.0000 & 0.0001 & 0.0000 & 0.0001 & 0.0000 & 0.0000 & 0.0000 \\
Random & 0.1000 & \textemdash{} & 0.0454 & \textemdash{} & 0.1000 & 0.0454 & 0.1000 & 0.0454 & 0.1000 & 0.0454 & 0.1000 & 0.0454 \\
InvPop & 0.1528 & \textemdash{} & 0.0742 & \textemdash{} & 0.2770 & 0.1349 & 0.0035 & 0.0012 & 0.1548 & 0.0751 & 0.1498 & 0.0728 \\
LLM-S4C & 0.2803 $\pm$ 0.0107\textsuperscript{*} & 0.0009 & 0.1435 $\pm$ 0.0059\textsuperscript{*} & 0.0009 & 0.2405 $\pm$ 0.0102 & 0.1199 $\pm$ 0.0051 & 0.3281 $\pm$ 0.0120 & 0.1718 $\pm$ 0.0076 & 0.2799 $\pm$ 0.0081 & 0.1452 $\pm$ 0.0039 & 0.2808 $\pm$ 0.0167 & 0.1409 $\pm$ 0.0094 \\
LLM-SA & 0.3124 $\pm$ 0.0039 & \textemdash{} & 0.1637 $\pm$ 0.0027 & \textemdash{} & 0.2796 $\pm$ 0.0035 & 0.1426 $\pm$ 0.0030 & 0.3519 $\pm$ 0.0061 & 0.1890 $\pm$ 0.0033 & 0.3068 $\pm$ 0.0046 & 0.1602 $\pm$ 0.0021 & 0.3210 $\pm$ 0.0043 & 0.1689 $\pm$ 0.0038 \\
LLM-SA-Adapter & 0.3070 $\pm$ 0.0038 & 0.3372 & 0.1596 $\pm$ 0.0025 & 0.1608 & 0.2573 $\pm$ 0.0046 & 0.1313 $\pm$ 0.0024 & 0.3667 $\pm$ 0.0060 & 0.1935 $\pm$ 0.0040 & 0.3015 $\pm$ 0.0035 & 0.1560 $\pm$ 0.0017 & 0.3153 $\pm$ 0.0069 & 0.1650 $\pm$ 0.0050 \\
LLM-SA-TargetOnly & 0.2909 $\pm$ 0.0021\textsuperscript{*} & 0.0009 & 0.1506 $\pm$ 0.0011\textsuperscript{*} & 0.0009 & 0.2606 $\pm$ 0.0050 & 0.1312 $\pm$ 0.0025 & 0.3274 $\pm$ 0.0050 & 0.1740 $\pm$ 0.0013 & 0.2861 $\pm$ 0.0082 & 0.1493 $\pm$ 0.0040 & 0.2984 $\pm$ 0.0087 & 0.1525 $\pm$ 0.0046 \\
LLM-S4C-ShufUser & 0.2803 $\pm$ 0.0105\textsuperscript{*} & 0.0009 & 0.1429 $\pm$ 0.0061\textsuperscript{*} & 0.0009 & 0.2397 $\pm$ 0.0116 & 0.1184 $\pm$ 0.0058 & 0.3291 $\pm$ 0.0110 & 0.1724 $\pm$ 0.0070 & 0.2802 $\pm$ 0.0057 & 0.1448 $\pm$ 0.0035 & 0.2804 $\pm$ 0.0217 & 0.1402 $\pm$ 0.0111 \\
LLM-S4C-TargetOnly & 0.2792 $\pm$ 0.0121\textsuperscript{*} & 0.0009 & 0.1432 $\pm$ 0.0065\textsuperscript{*} & 0.0009 & 0.2386 $\pm$ 0.0136 & 0.1193 $\pm$ 0.0074 & 0.3279 $\pm$ 0.0115 & 0.1718 $\pm$ 0.0069 & 0.2782 $\pm$ 0.0096 & 0.1447 $\pm$ 0.0047 & 0.2807 $\pm$ 0.0191 & 0.1408 $\pm$ 0.0105 \\
LLM-S4C-Target-WD & 0.3126 $\pm$ 0.0109 & 0.9740 & 0.1661 $\pm$ 0.0061 & 0.3792 & 0.2646 $\pm$ 0.0095 & 0.1373 $\pm$ 0.0052 & 0.3702 $\pm$ 0.0134 & 0.2009 $\pm$ 0.0087 & 0.3244 $\pm$ 0.0141 & 0.1739 $\pm$ 0.0096 & 0.2945 $\pm$ 0.0197 & 0.1543 $\pm$ 0.0103 \\
SASRec & 0.2259 $\pm$ 0.0053\textsuperscript{*} & 0.0009 & 0.1210 $\pm$ 0.0046\textsuperscript{*} & 0.0009 & 0.1602 $\pm$ 0.0065 & 0.0799 $\pm$ 0.0037 & 0.3050 $\pm$ 0.0054 & 0.1704 $\pm$ 0.0058 & 0.2225 $\pm$ 0.0058 & 0.1171 $\pm$ 0.0042 & 0.2312 $\pm$ 0.0093 & 0.1269 $\pm$ 0.0064 \\
LLM-ESR & 0.2328 $\pm$ 0.0044\textsuperscript{*} & 0.0009 & 0.1133 $\pm$ 0.0019\textsuperscript{*} & 0.0009 & 0.1734 $\pm$ 0.0037 & 0.0813 $\pm$ 0.0019 & 0.3043 $\pm$ 0.0071 & 0.1518 $\pm$ 0.0037 & 0.2255 $\pm$ 0.0058 & 0.1087 $\pm$ 0.0029 & 0.2440 $\pm$ 0.0036 & 0.1204 $\pm$ 0.0009 \\
LLM4CDSR & 0.2886 $\pm$ 0.0069\textsuperscript{*} & 0.0009 & 0.1472 $\pm$ 0.0031\textsuperscript{*} & 0.0009 & 0.2284 $\pm$ 0.0059 & 0.1134 $\pm$ 0.0026 & 0.3610 $\pm$ 0.0091 & 0.1879 $\pm$ 0.0041 & 0.2842 $\pm$ 0.0071 & 0.1438 $\pm$ 0.0031 & 0.2954 $\pm$ 0.0069 & 0.1524 $\pm$ 0.0034 \\
\bottomrule
\end{tabular}
}
\par\smallskip\noindent{\footnotesize\textit{Note.} Results for LLM-S4C, LLM-S4C-ShufUser, LLM-S4C-TargetOnly, and LLM-S4C-Target-WD are averaged over 10 random seeds. Results for the other baselines are averaged over five random seeds. An asterisk indicates a statistically significant difference from LLM-SA after Holm correction for multiple comparisons ($p<0.05$). A dash indicates that no adjusted $p$-value is reported.}\par
\end{table}

\subsection{Which Cross-Domain Dependencies Are Detectable?}\label{sec:channel-diagnostics}

\paragraph{Item semantics and adapter structure.}
For long-tail items with sparse interactions, it is difficult to learn reliable representations from interaction histories alone. Prior work suggests that LLM semantic embeddings can not only improve the quality of item representations~\cite{harte2023leveraging,ref01} but also enable cross-domain preference transfer by building domain-independent semantic bridges~\cite{ref17,ref14}. We first address the core question for the item channel: whether source-domain item semantics can enable genuine cross-domain knowledge transfer and allow the model to learn generalizable mapping rules from the LLM semantic space to the sequential recommendation interaction space. To this end, we build a dual-branch adapter module on top of LLM-SA ~\cite{ref01}. In preliminary experiments, we observed that performance improves under these settings: a unified PCA transformation, removal of the source-domain alignment loss, and source-side-only relaxation of the user-overlap requirement. We therefore adopt these settings and design two control experiments. The first randomly permutes the rows of the source-domain LLM item embedding table to break the one-to-one correspondence between item text semantic embeddings and collaborative interaction behaviors. The second sets $\lambda_{\text{src}} = 0$ to remove source-domain recommendation supervision.
On Dataset 1, LLM-SA-Adapter improves Recall@10 over LLM-SA by about 2.01 percentage points (Table~\ref{tab:item-1}). Its gain has Holm-adjusted $p=0.0526$ with random negatives and $p=0.0140$ with popularity-matched negatives. Correct versus permuted source item semantics gives a Recall@10 difference of 0.57 percentage points, with interval $[-0.0119,\,0.0229]$ (Table~\ref{tab:bootstrap-control1}). This experiment does not detect a benefit from the correct source semantic correspondence, but its interval leaves appreciable effects unresolved.

\begin{table}[H]
\centering
\caption{Dataset 1: Item-Channel Control Results}
\label{tab:item-1}
\scriptsize
\setlength{\tabcolsep}{3pt}
\resizebox{\linewidth}{!}{%
\begin{tabular}{lrrrrrrrrrr}
\toprule
Model & Recall@10 & NDCG@10 & \shortstack[r]{Group 1\\Recall@10} & \shortstack[r]{Group 1\\NDCG@10} & \shortstack[r]{Group 2\\Recall@10} & \shortstack[r]{Group 2\\NDCG@10} & \shortstack[r]{With source\\Recall@10} & \shortstack[r]{With source\\NDCG@10} & \shortstack[r]{Without source\\Recall@10} & \shortstack[r]{Without source\\NDCG@10} \\
\midrule
Pop & 0.0000 & 0.0000 & 0.0000 & 0.0000 & 0.0000 & 0.0000 & 0.0000 & 0.0000 & 0.0000 & 0.0000 \\
Random & 0.1000 & 0.0454 & 0.1000 & 0.0454 & 0.1000 & 0.0454 & 0.1000 & 0.0454 & 0.1000 & 0.0454 \\
InvPop & 0.1915 & 0.0927 & 0.2116 & 0.1029 & 0.0244 & 0.0080 & 0.1939 & 0.0944 & 0.1888 & 0.0907 \\
LLM-SA & 0.3547 $\pm$ 0.0071 & 0.1754 $\pm$ 0.0061 & 0.3465 $\pm$ 0.0065 & 0.1714 $\pm$ 0.0050 & 0.4233 $\pm$ 0.0225 & 0.2080 $\pm$ 0.0185 & 0.3356 $\pm$ 0.0104 & 0.1670 $\pm$ 0.0090 & 0.3773 $\pm$ 0.0160 & 0.1852 $\pm$ 0.0077 \\
LLM-SA-Adapter & 0.3749 $\pm$ 0.0095 & 0.1885 $\pm$ 0.0091 & 0.3668 $\pm$ 0.0105 & 0.1841 $\pm$ 0.0095 & 0.4417 $\pm$ 0.0194 & 0.2250 $\pm$ 0.0086 & 0.3492 $\pm$ 0.0076 & 0.1760 $\pm$ 0.0089 & 0.4052 $\pm$ 0.0149 & 0.2032 $\pm$ 0.0136 \\
LLM-SA-ShufItem & 0.3692 $\pm$ 0.0110 & 0.1836 $\pm$ 0.0058 & 0.3612 $\pm$ 0.0122 & 0.1792 $\pm$ 0.0075 & 0.4356 $\pm$ 0.0253 & 0.2197 $\pm$ 0.0184 & 0.3490 $\pm$ 0.0093 & 0.1722 $\pm$ 0.0047 & 0.3931 $\pm$ 0.0247 & 0.1970 $\pm$ 0.0118 \\
\bottomrule
\end{tabular}
}
\end{table}

\begin{table}[H]
\centering
\caption{Dataset 1: Paired Bootstrap Tests for Main Results}
\label{tab:bootstrap-main1}
\scriptsize
\setlength{\tabcolsep}{3pt}
\resizebox{\linewidth}{!}{%
\begin{tabular}{lrrrrrr}
\toprule
Comparison & $\Delta$Recall@10 & 95\% bootstrap CI & $p$-value & $\Delta$NDCG@10 & 95\% bootstrap CI & $p$-value \\
\midrule
LLM-SA \& LLM-SA-UserOnly & -0.0273 & [-0.0477, -0.0075] & 0.0098 & -0.0280 & [-0.0417, -0.0145] & 0.0002 \\
LLM-SA \& LLM-SA-TargetOnly & -0.0267 & [-0.0472, -0.0065] & 0.0112 & -0.0254 & [-0.0397, -0.0115] & 0.0005 \\
LLM-SA \& LLM-S4C & -0.0300 & [-0.0491, -0.0110] & 0.0015 & -0.0282 & [-0.0404, -0.0162] & 0.0001 \\
LLM-SA \& SASRec & 0.0785 & [0.0554, 0.1022] & 0.0001 & 0.0223 & [0.0071, 0.0373] & 0.0054 \\
LLM-SA \& LLM-SA-Adapter & -0.0201 & [-0.0380, -0.0023] & 0.0263 & -0.0131 & [-0.0251, -0.0007] & 0.0357 \\
LLM-SA \& LLM-S4C-ShufUser & -0.0250 & [-0.0426, -0.0072] & 0.0058 & -0.0293 & [-0.0416, -0.0170] & 0.0001 \\
LLM-SA \& LLM-S4C-TargetOnly & -0.0248 & [-0.0425, -0.0071] & 0.0068 & -0.0251 & [-0.0373, -0.0128] & 0.0001 \\
LLM-SA \& LLM-S4C-Target-WD & -0.0292 & [-0.0466, -0.0124] & 0.0014 & -0.0241 & [-0.0350, -0.0134] & 0.0002 \\
LLM-SA \& LLM-ESR & -0.0038 & [-0.0285, 0.0204] & 0.7610 & -0.0055 & [-0.0210, 0.0102] & 0.4766 \\
LLM-SA \& LLM4CDSR & -0.0419 & [-0.0650, -0.0196] & 0.0005 & -0.0351 & [-0.0513, -0.0195] & 0.0002 \\
\bottomrule
\end{tabular}
}
\end{table}

\begin{table}[H]
\centering
\caption{Dataset 1: Paired Bootstrap Tests for Controls}
\label{tab:bootstrap-control1}
\scriptsize
\setlength{\tabcolsep}{3pt}
\resizebox{\linewidth}{!}{%
\begin{tabular}{lrrrrrrrr}
\toprule
Comparison & $\Delta$Recall@10 & 95\% bootstrap CI & $p$-value & \shortstack[r]{Holm-adjusted\\$p$-value} & $\Delta$NDCG@10 & 95\% bootstrap CI & $p$-value & \shortstack[r]{Holm-adjusted\\$p$-value} \\
\midrule
LLM-S4C \& LLM-SA-Adapter & 0.0098 & [-0.0088, 0.0287] & 0.3053 & 1.0000 & 0.0151 & [0.0026, 0.0281] & 0.0210 & 0.3360 \\
LLM-SA-Adapter \& LLM-SA-ShufItem & 0.0057 & [-0.0119, 0.0229] & 0.5241 & 1.0000 & 0.0049 & [-0.0064, 0.0158] & 0.3775 & 1.0000 \\
LLM-SA-UserOnly \& LLM-SA-TargetOnly & 0.0005 & [-0.0176, 0.0192] & 0.9525 & 1.0000 & 0.0026 & [-0.0089, 0.0145] & 0.6453 & 1.0000 \\
LLM-SA-UserOnly \& LLM-SA-RandUser & 0.0026 & [-0.0184, 0.0232] & 0.8038 & 1.0000 & 0.0042 & [-0.0087, 0.0169] & 0.5201 & 1.0000 \\
LLM-S4C \& LLM-S4C-ShufUser & 0.0049 & [-0.0084, 0.0184] & 0.4655 & 1.0000 & -0.0011 & [-0.0085, 0.0060] & 0.7628 & 1.0000 \\
LLM-S4C \& LLM-S4C-TargetOnly & 0.0052 & [-0.0084, 0.0192] & 0.4445 & 1.0000 & 0.0032 & [-0.0044, 0.0109] & 0.4022 & 1.0000 \\
LLM-S4C \& LLM-SA-TargetOnly & 0.0032 & [-0.0139, 0.0199] & 0.6958 & 1.0000 & 0.0029 & [-0.0083, 0.0137] & 0.5908 & 1.0000 \\
LLM-S4C \& LLM-S4C-Target-WD & 0.0008 & [-0.0136, 0.0151] & 0.9109 & 1.0000 & 0.0041 & [-0.0036, 0.0118] & 0.2903 & 1.0000 \\
LLM-S4C \& LLM-ESR & 0.0261 & [0.0005, 0.0510] & 0.0429 & 0.6863 & 0.0227 & [0.0062, 0.0387] & 0.0064 & 0.1088 \\
LLM-S4C \& LLM4CDSR & -0.0119 & [-0.0348, 0.0104] & 0.2993 & 1.0000 & -0.0069 & [-0.0232, 0.0085] & 0.3993 & 1.0000 \\
LLM4CDSR \& LLM4CDSR-w/o Profile & 0.0026 & [-0.0125, 0.0175] & 0.7156 & 1.0000 & 0.0050 & [-0.0049, 0.0152] & 0.3231 & 1.0000 \\
LLM4CDSR \& LLM4CDSR-TargetOnly & 0.0111 & [-0.0046, 0.0264] & 0.1531 & 1.0000 & 0.0061 & [-0.0048, 0.0166] & 0.2578 & 1.0000 \\
LLM4CDSR \& LLM4CDSR-ShufUser & 0.0074 & [-0.0102, 0.0256] & 0.4058 & 1.0000 & 0.0047 & [-0.0066, 0.0162] & 0.4015 & 1.0000 \\
LLM4CDSR \& LLM4CDSR-ShufItem & 0.0184 & [0.0031, 0.0339] & 0.0199 & 0.3383 & 0.0117 & [0.0015, 0.0220] & 0.0266 & 0.3990 \\
LLM4CDSR-ShufItem \& LLM4CDSR-TargetOnly & -0.0074 & [-0.0224, 0.0074] & 0.3272 & 1.0000 & -0.0056 & [-0.0144, 0.0030] & 0.2012 & 1.0000 \\
LLM4CDSR \& LLM4CDSR-NoSrc-at-Test & -0.0024 & [-0.0100, 0.0049] & 0.5303 & 1.0000 & -0.0021 & [-0.0061, 0.0017] & 0.2807 & 1.0000 \\
LLM4CDSR \& LLM4CDSR-AuxOnly & 0.0000 & [-0.0164, 0.0166] & 0.9998 & 1.0000 & -0.0011 & [-0.0112, 0.0089] & 0.8285 & 1.0000 \\
\bottomrule
\end{tabular}
}
\end{table}

\begin{table}[H]
\centering
\caption{Dataset 2: Paired Bootstrap Tests for Main Results}
\label{tab:bootstrap-main2}
\scriptsize
\setlength{\tabcolsep}{3pt}
\resizebox{\linewidth}{!}{%
\begin{tabular}{lrrrrrr}
\toprule
Comparison & $\Delta$Recall@10 & 95\% bootstrap CI & $p$-value & $\Delta$NDCG@10 & 95\% bootstrap CI & $p$-value \\
\midrule
LLM-SA \& LLM-SA-TargetOnly & -0.0240 & [-0.0441, -0.0047] & 0.0169 & -0.0156 & [-0.0280, -0.0035] & 0.0131 \\
LLM-SA \& LLM-S4C & -0.0231 & [-0.0411, -0.0049] & 0.0114 & -0.0113 & [-0.0226, 0.0003] & 0.0537 \\
LLM-SA \& SASRec & 0.1040 & [0.0795, 0.1286] & 0.0001 & 0.0464 & [0.0319, 0.0611] & 0.0001 \\
LLM-SA \& LLM-SA-Adapter & -0.0032 & [-0.0274, 0.0196] & 0.7989 & 0.0010 & [-0.0108, 0.0130] & 0.8719 \\
LLM-SA \& LLM-S4C-ShufUser & -0.0219 & [-0.0407, -0.0037] & 0.0198 & -0.0124 & [-0.0238, -0.0012] & 0.0305 \\
LLM-SA \& LLM-S4C-TargetOnly & -0.0248 & [-0.0435, -0.0061] & 0.0106 & -0.0137 & [-0.0246, -0.0027] & 0.0135 \\
LLM-SA \& LLM-S4C-Target-WD & -0.0192 & [-0.0368, -0.0009] & 0.0373 & -0.0110 & [-0.0215, -0.0005] & 0.0398 \\
LLM-SA \& LLM-ESR & -0.0034 & [-0.0272, 0.0194] & 0.7831 & 0.0093 & [-0.0033, 0.0216] & 0.1507 \\
LLM-SA \& LLM4CDSR & -0.0192 & [-0.0409, 0.0031] & 0.0883 & -0.0060 & [-0.0191, 0.0064] & 0.3465 \\
\bottomrule
\end{tabular}
}
\end{table}

\begin{table}[H]
\centering
\caption{Dataset 2: Paired Bootstrap Tests for Controls}
\label{tab:bootstrap-2}
\scriptsize
\setlength{\tabcolsep}{3pt}
\resizebox{\linewidth}{!}{%
\begin{tabular}{lrrrrrrrr}
\toprule
Comparison & $\Delta$Recall@10 & 95\% bootstrap CI & $p$-value & \shortstack[r]{Holm-adjusted\\$p$-value} & $\Delta$NDCG@10 & 95\% bootstrap CI & $p$-value & \shortstack[r]{Holm-adjusted\\$p$-value} \\
\midrule
LLM-S4C \& LLM-SA-Adapter & 0.0199 & [-0.0041, 0.0432] & 0.0978 & 0.8801 & 0.0123 & [-0.0007, 0.0252] & 0.0639 & 0.5750 \\
LLM-S4C \& LLM-S4C-ShufUser & 0.0011 & [-0.0134, 0.0157] & 0.8720 & 1.0000 & -0.0012 & [-0.0104, 0.0081] & 0.8042 & 1.0000 \\
LLM-S4C \& LLM-S4C-TargetOnly & -0.0017 & [-0.0162, 0.0126] & 0.8120 & 1.0000 & -0.0024 & [-0.0110, 0.0061] & 0.5817 & 1.0000 \\
LLM-S4C \& LLM-SA-TargetOnly & -0.0009 & [-0.0175, 0.0152] & 0.9029 & 1.0000 & -0.0043 & [-0.0151, 0.0064] & 0.4236 & 1.0000 \\
LLM-S4C \& LLM-S4C-Target-WD & 0.0039 & [-0.0112, 0.0194] & 0.5976 & 1.0000 & 0.0002 & [-0.0090, 0.0099] & 0.9607 & 1.0000 \\
LLM-S4C \& LLM-ESR & 0.0197 & [-0.0015, 0.0404] & 0.0647 & 0.6469 & 0.0205 & [0.0076, 0.0331] & 0.0008 & 0.0096 \\
LLM-S4C \& LLM4CDSR & 0.0039 & [-0.0171, 0.0244] & 0.7168 & 1.0000 & 0.0052 & [-0.0090, 0.0193] & 0.4683 & 1.0000 \\
LLM4CDSR \& LLM4CDSR-w/o Profile & 0.0102 & [-0.0082, 0.0282] & 0.2730 & 1.0000 & 0.0024 & [-0.0088, 0.0133] & 0.6481 & 1.0000 \\
LLM4CDSR \& LLM4CDSR-TargetOnly & -0.0243 & [-0.0434, -0.0050] & 0.0144 & 0.1728 & -0.0177 & [-0.0281, -0.0070] & 0.0008 & 0.0096 \\
LLM4CDSR \& LLM4CDSR-ShufUser & 0.0019 & [-0.0147, 0.0187] & 0.8210 & 1.0000 & -0.0037 & [-0.0141, 0.0062] & 0.4766 & 1.0000 \\
LLM4CDSR \& LLM4CDSR-NoSrc-at-Test & -0.0059 & [-0.0116, -0.0004] & 0.0430 & 0.4730 & -0.0030 & [-0.0061, -0.0001] & 0.0549 & 0.5489 \\
LLM4CDSR \& LLM4CDSR-AuxOnly & -0.0032 & [-0.0200, 0.0141] & 0.7141 & 1.0000 & -0.0052 & [-0.0153, 0.0048] & 0.2917 & 1.0000 \\
\bottomrule
\end{tabular}
}
\end{table}

\begin{table}[H]
\centering
\caption{Dataset 3: Paired Bootstrap Tests for Main Results}
\label{tab:bootstrap-main3}
\scriptsize
\setlength{\tabcolsep}{3pt}
\resizebox{\linewidth}{!}{%
\begin{tabular}{lrrrrrr}
\toprule
Comparison & $\Delta$Recall@10 & 95\% bootstrap CI & $p$-value & $\Delta$NDCG@10 & 95\% bootstrap CI & $p$-value \\
\midrule
LLM-SA \& LLM-SA-TargetOnly & 0.0215 & [0.0146, 0.0287] & 0.0001 & 0.0131 & [0.0089, 0.0172] & 0.0001 \\
LLM-SA \& LLM-S4C & 0.0322 & [0.0228, 0.0415] & 0.0001 & 0.0202 & [0.0148, 0.0256] & 0.0001 \\
LLM-SA \& SASRec & 0.0865 & [0.0764, 0.0971] & 0.0001 & 0.0427 & [0.0354, 0.0500] & 0.0001 \\
LLM-SA \& LLM-SA-Adapter & 0.0055 & [-0.0022, 0.0131] & 0.1686 & 0.0041 & [-0.0005, 0.0087] & 0.0804 \\
LLM-SA \& LLM-S4C-ShufUser & 0.0321 & [0.0230, 0.0413] & 0.0001 & 0.0207 & [0.0152, 0.0262] & 0.0001 \\
LLM-SA \& LLM-S4C-TargetOnly & 0.0333 & [0.0234, 0.0432] & 0.0001 & 0.0205 & [0.0148, 0.0262] & 0.0001 \\
LLM-SA \& LLM-S4C-Target-WD & -0.0001 & [-0.0094, 0.0089] & 0.9740 & -0.0025 & [-0.0080, 0.0029] & 0.3792 \\
LLM-SA \& LLM-ESR & 0.0796 & [0.0702, 0.0889] & 0.0001 & 0.0504 & [0.0447, 0.0558] & 0.0001 \\
LLM-SA \& LLM4CDSR & 0.0238 & [0.0134, 0.0339] & 0.0001 & 0.0165 & [0.0107, 0.0222] & 0.0001 \\
\bottomrule
\end{tabular}
}

\end{table}
\begin{table}[H]
\centering
\caption{Dataset 3: Paired Bootstrap Tests for Controls}
\label{tab:bootstrap-3}
\scriptsize
\setlength{\tabcolsep}{3pt}
\resizebox{\linewidth}{!}{%
\begin{tabular}{lrrrrrrrr}
\toprule
Comparison & $\Delta$Recall@10 & 95\% bootstrap CI & $p$-value & \shortstack[r]{Holm-adjusted\\$p$-value} & $\Delta$NDCG@10 & 95\% bootstrap CI & $p$-value & \shortstack[r]{Holm-adjusted\\$p$-value} \\
\midrule
LLM-S4C \& LLM-SA-Adapter & -0.0267 & [-0.0359, -0.0177] & 0.0001 & 0.0012 & -0.0161 & [-0.0213, -0.0109] & 0.0001 & 0.0012 \\
LLM-S4C \& LLM-S4C-ShufUser & -0.0000 & [-0.0093, 0.0097] & 0.9988 & 1.0000 & 0.0005 & [-0.0047, 0.0059] & 0.8483 & 1.0000 \\
LLM-S4C \& LLM-S4C-TargetOnly & 0.0011 & [-0.0088, 0.0112] & 0.8287 & 1.0000 & 0.0003 & [-0.0052, 0.0058] & 0.9081 & 1.0000 \\
LLM-S4C \& LLM-SA-TargetOnly & -0.0106 & [-0.0188, -0.0025] & 0.0131 & 0.1179 & -0.0071 & [-0.0117, -0.0026] & 0.0026 & 0.0234 \\
LLM-S4C \& LLM-S4C-Target-WD & -0.0323 & [-0.0426, -0.0222] & 0.0001 & 0.0012 & -0.0227 & [-0.0285, -0.0170] & 0.0001 & 0.0012 \\
LLM-S4C \& LLM-ESR & 0.0474 & [0.0373, 0.0577] & 0.0001 & 0.0012 & 0.0302 & [0.0244, 0.0359] & 0.0001 & 0.0012 \\
LLM-S4C \& LLM4CDSR & -0.0083 & [-0.0193, 0.0026] & 0.1328 & 0.9295 & -0.0037 & [-0.0097, 0.0022] & 0.2215 & 1.0000 \\
LLM4CDSR \& LLM4CDSR-w/o Profile & -0.0038 & [-0.0116, 0.0043] & 0.3339 & 1.0000 & -0.0020 & [-0.0056, 0.0016] & 0.2740 & 1.0000 \\
LLM4CDSR \& LLM4CDSR-TargetOnly & -0.0035 & [-0.0110, 0.0041] & 0.3599 & 1.0000 & -0.0017 & [-0.0055, 0.0020] & 0.3705 & 1.0000 \\
LLM4CDSR \& LLM4CDSR-ShufUser & 0.0029 & [-0.0047, 0.0109] & 0.4613 & 1.0000 & 0.0019 & [-0.0019, 0.0058] & 0.3257 & 1.0000 \\
LLM4CDSR \& LLM4CDSR-NoSrc-at-Test & 0.0023 & [-0.0001, 0.0047] & 0.0657 & 0.5255 & 0.0003 & [-0.0007, 0.0015] & 0.5301 & 1.0000 \\
LLM4CDSR \& LLM4CDSR-AuxOnly & 0.0053 & [-0.0028, 0.0139] & 0.2047 & 1.0000 & 0.0025 & [-0.0014, 0.0065] & 0.2087 & 1.0000 \\
\bottomrule
\end{tabular}
}
\end{table}

The $\lambda_{\mathrm{src}}=0$ control removes source recommendation supervision while retaining the dual-branch architecture and semantic preprocessing. The supervised model minus this control has intervals $[-0.0091,\,0.0258]$ with random negatives and $[-0.0085,\,0.0286]$ with popularity-matched negatives (Table~\ref{tab:item-lambda0-bootstrap}). With popularity-matched negatives, LLM-SA-Adapter (\(\lambda_\text{src}=0\)) also achieves a higher Recall@10 than LLM-SA. The 95\% bootstrap confidence interval for LLM-SA minus LLM-SA-Adapter (\(\lambda_\text{src}=0\)) is $[-0.0434,\,-0.0066]$. Architecture changes can therefore improve performance without source recommendation supervision. These contrasts do not establish that architecture explains the entire gain, or that regularization is its unique cause.

\begin{table}[H]
\centering
\caption{Dataset 1: Paired Bootstrap Tests for the Item Channel}
\label{tab:item-lambda0-bootstrap}
\scriptsize
\setlength{\tabcolsep}{3pt}
\resizebox{\linewidth}{!}{%
\begin{tabular}{lrrrrrrr}
\toprule
Negative setting & Comparison & $\Delta$Recall@10 & 95\% bootstrap CI & $p$-value & $\Delta$NDCG@10 & 95\% bootstrap CI & $p$-value \\
\midrule
\textit{Random negatives}
& LLM-SA \& LLM-SA-Adapter & -0.0201 & [-0.0380, -0.0023] & 0.0263 & -0.0131 & [-0.0251, -0.0007] & 0.0357 \\
& LLM-SA \& LLM-SA-Adapter (\(\lambda_\text{src}=0\)) & -0.0118 & [-0.0291, 0.0054] & 0.1758 & -0.0075 & [-0.0199, 0.0039] & 0.2057 \\
& LLM-SA-Adapter \& LLM-SA-Adapter (\(\lambda_\text{src}=0\)) & 0.0083 & [-0.0091, 0.0258] & 0.3423 & 0.0056 & [-0.0068, 0.0177] & 0.3538 \\
\midrule
\textit{Popularity-matched negatives}
& LLM-SA \& LLM-SA-Adapter & -0.0344 & [-0.0545, -0.0142] & 0.0020 & -0.0227 & [-0.0350, -0.0106] & 0.0003 \\
& LLM-SA \& LLM-SA-Adapter (\(\lambda_\text{src}=0\)) & -0.0248 & [-0.0434, -0.0066] & 0.0086 & -0.0159 & [-0.0279, -0.0043] & 0.0099 \\
& LLM-SA-Adapter \& LLM-SA-Adapter (\(\lambda_\text{src}=0\)) & 0.0096 & [-0.0085, 0.0286] & 0.3122 & 0.0068 & [-0.0041, 0.0181] & 0.2179 \\
\bottomrule
\end{tabular}
}
\end{table}

\paragraph{User embeddings and correct matching.}
From the perspective of the user branch, the central research question is whether the preference information of overlapping users can be transferred more effectively across domains after item semantic signals are introduced. To investigate this question, we design a user ID embedding module for overlapping users based on LLM-SA~\cite{ref01}, with two control settings. In the first setting, we enable the user ID embedding module for a randomly selected 65\% of target-domain users, matching the proportion of overlapping users in the training set. In the second setting, the shared embedding module is trained only on the target domain, and the branch input is set to a zero vector for users without source-domain interactions. LLM-SA-UserOnly attains Recall@10 of 0.3820 on Dataset 1, compared with 0.3814 for LLM-SA-TargetOnly and 0.3793 when a user module is enabled for randomly selected users (Table~\ref{tab:user-1}). The Recall@10 confidence intervals are $[-0.0176,\,0.0192]$ for UserOnly minus TargetOnly and $[-0.0184,\,0.0232]$ for UserOnly minus RandUser. Meanwhile, the user embedding module delivers an absolute Recall@10 improvement of 2.67 percentage points (7.53\% relative) over LLM-SA, while RandUser obtains an absolute gain of 2.46 percentage points (6.94\% relative). Under the TargetOnly setting, users with no source-domain interactions cannot draw on source-domain knowledge, yet they still show an absolute Recall@10 increase of 2.87 percentage points. This improvement is marginally larger than the gain observed for users with source-domain interactions. Target-domain user parameters can thus account for much of the observed point-estimate improvement over LLM-SA without establishing an added benefit of correct cross-domain user information. The experiments do not distinguish capacity, optimization, and implicit regularization as explanations for this target-domain effect.

\begin{table}[H]
\centering
\caption{Dataset 1: User-Channel Control Results}
\label{tab:user-1}
\scriptsize
\setlength{\tabcolsep}{3pt}
\resizebox{\linewidth}{!}{%
\begin{tabular}{lrrrrrrrrrr}
\toprule
Model & Recall@10 & NDCG@10 & \shortstack[r]{Group 1\\Recall@10} & \shortstack[r]{Group 1\\NDCG@10} & \shortstack[r]{Group 2\\Recall@10} & \shortstack[r]{Group 2\\NDCG@10} & \shortstack[r]{With source\\Recall@10} & \shortstack[r]{With source\\NDCG@10} & \shortstack[r]{Without source\\Recall@10} & \shortstack[r]{Without source\\NDCG@10} \\
\midrule
Pop & 0.0000 & 0.0000 & 0.0000 & 0.0000 & 0.0000 & 0.0000 & 0.0000 & 0.0000 & 0.0000 & 0.0000 \\
Random & 0.1000 & 0.0454 & 0.1000 & 0.0454 & 0.1000 & 0.0454 & 0.1000 & 0.0454 & 0.1000 & 0.0454 \\
InvPop & 0.1915 & 0.0927 & 0.2116 & 0.1029 & 0.0244 & 0.0080 & 0.1939 & 0.0944 & 0.1888 & 0.0907 \\
LLM-SA & 0.3547 $\pm$ 0.0071 & 0.1754 $\pm$ 0.0061 & 0.3465 $\pm$ 0.0065 & 0.1714 $\pm$ 0.0050 & 0.4233 $\pm$ 0.0225 & 0.2080 $\pm$ 0.0185 & 0.3356 $\pm$ 0.0104 & 0.1670 $\pm$ 0.0090 & 0.3773 $\pm$ 0.0160 & 0.1852 $\pm$ 0.0077 \\
LLM-SA-UserOnly & 0.3820 $\pm$ 0.0118\textsuperscript{*} & 0.2033 $\pm$ 0.0073\textsuperscript{*} & 0.3724 $\pm$ 0.0130 & 0.1986 $\pm$ 0.0077 & 0.4614 $\pm$ 0.0354 & 0.2432 $\pm$ 0.0119 & 0.3614 $\pm$ 0.0173 & 0.1985 $\pm$ 0.0114 & 0.4063 $\pm$ 0.0054 & 0.2092 $\pm$ 0.0053 \\
LLM-SA-TargetOnly & 0.3814 $\pm$ 0.0113\textsuperscript{*} & 0.2007 $\pm$ 0.0094\textsuperscript{*} & 0.3732 $\pm$ 0.0128 & 0.1972 $\pm$ 0.0099 & 0.4503 $\pm$ 0.0232 & 0.2303 $\pm$ 0.0097 & 0.3606 $\pm$ 0.0188 & 0.1957 $\pm$ 0.0095 & 0.4060 $\pm$ 0.0171 & 0.2066 $\pm$ 0.0122 \\
LLM-SA-RandUser & 0.3793 $\pm$ 0.0120 & 0.1992 $\pm$ 0.0079 & 0.3735 $\pm$ 0.0136 & 0.1969 $\pm$ 0.0085 & 0.4282 $\pm$ 0.0346 & 0.2177 $\pm$ 0.0140 & 0.3582 $\pm$ 0.0159 & 0.1887 $\pm$ 0.0107 & 0.4043 $\pm$ 0.0113 & 0.2116 $\pm$ 0.0067 \\
\bottomrule
\end{tabular}
}
\par\smallskip\noindent{\footnotesize\textit{Note.} An asterisk marks an overall Recall@10 or NDCG@10 result that differs significantly from LLM-SA after Holm correction for multiple comparisons ($p<0.05$).}\par
\end{table}

\paragraph{Joint analysis of the user and item channels.}
For the joint model, we examine whether the user ID embedding module yields gains through the same mechanism in the two-channel setting as in the user-channel-only setting, and whether such gains derive from genuine cross-domain preference transfer. To this end, we combine the dual-branch adapter with the shared user embeddings to form the joint model LLM-S4C, and design several controls: shuffling the cross-domain pairings of overlapping users, an identity permutation that assigns source-domain representations to mismatched target-domain users; training the shared user embeddings in the target domain only, with source-domain updates removed; the same target-only training with an additional regularization term; and training without source-domain data.

On Dataset~1, the 95\% bootstrap confidence intervals for LLM-S4C minus LLM-SA-Adapter are $[-0.0088,\,0.0287]$ for Recall@10 and $[0.0026,\,0.0281]$ for NDCG@10. Overall, combining the two modules yields no statistically significant Recall@10 improvement and offers only weak evidence of an NDCG@10 gain. However, introducing the shared user embeddings raises both gating weights, $g_{\mathrm{source}}$ and $g_{\mathrm{target}}$, so that the model places greater weight on the domain-specific adapters at the expense of the shared adapter. After Holm correction for multiple comparisons, the $p$-value for this NDCG@10 comparison is 0.3360 on Dataset~1 (unadjusted $p=0.0210$), offering only weak support for a positive effect, and 0.0012 on Dataset~3, indicating a statistically significant negative effect; on Dataset~2 the effect does not reach significance. Across the three datasets, the user channel emerges as the only component whose effect is not attributable to the large language model; its effect is generally modest in magnitude, and its direction is inconsistent across datasets.
 
LLM-S4C minus LLM-S4C-ShufUser has an interval of $[-0.0084,\,0.0184]$ on Dataset 1. Disabling source updates to its user module gives an interval of $[-0.0084,\,0.0192]$; adding target user weight decay gives $[-0.0136,\,0.0151]$ (Table~\ref{tab:bootstrap-control1}). Correct matching has no detectable benefit in these comparisons. Weight decay yields a similar point estimate, but does not establish either equivalence or the mechanism of the source-training effect. Identity permutation also retains other forms of shared training, so it cannot rule out population-level transfer. Dataset 3 illustrates a further attribution difficulty. LLM-S4C and its target-user-only variant both underperform LLM-SA, whereas LLM-S4C-Target-WD attains a similar Recall@10 mean (Table~\ref{tab:overall-3}). This pattern is consistent with sensitivity to the added user parameters and their regularization. Because both target-only and cross-domain constructions are affected, the decline should not automatically be called negative transfer. The datasets also differ in domain pair and sampling, so this contrast does not identify a causal effect of dataset size.

\paragraph{Mixed sequences and source use at prediction time.}
For the mixed-sequence channel, which concatenates the behavior sequences of the same user from the source and target domains and uses the concatenated sequences for both training and inference, we focus on the following questions: does the performance advantage of the mixed-sequence approach come from preference transfer enabled by linking the same user across domains, or from cross-domain sequence mixing itself, from source-domain item signals introduced at inference, or from the regularization and data augmentation effects of using source-domain samples only as auxiliary training data? We further ask whether the gains of this channel depend on the correct correspondence between item semantics and interactions. To answer these questions, we take LLM4CDSR~\cite{ref17} as a representative model and design five controlled experiments: shuffling the cross-domain sequence pairings of overlapping users and assigning source-domain sequences to mismatched overlapping users in the target domain (ShufUser); keeping the trained weights fixed and removing source-domain information only at evaluation (NoSrc-at-Test); removing the source-domain portions of overlapping users' mixed sequences during both training and evaluation while retaining users who appear only in the source domain and their sequences (AuxOnly); removing all source-domain data and training only on the target domain (TargetOnly); and randomly permuting the rows of the source-domain LLM item embedding table to break the one-to-one correspondence between item-text semantics and interaction behavior (ShufItem).

On Dataset~1, LLM4CDSR improves overall Recall@10 over LLM-S4C by 1.19 percentage points (3.09\% relative), with an interval of $[-0.0104,\,0.0348]$ for the difference. For LLM4CDSR on Dataset~1, correct versus permuted user matching gives an interval of $[-0.0102,\,0.0256]$. Removing source inputs only at inference gives $[-0.0100,\,0.0049]$, removal yields slightly better performance on Dataset~2, with an interval of $[-0.0116,\,-0.0004]$, and gives $[-0.0001,\,0.0047]$ on Dataset~3, while removing mixed source portions during training and inference but retaining auxiliary source training gives $[-0.0164,\,0.0166]$ (Table~\ref{tab:bootstrap-control1}). Semantic permutation reduces Recall@10 by 1.84 percentage points, with marginal interval $[0.0031,\,0.0339]$ and Holm-adjusted $p=0.3383$, and the interval for ShufItem minus TargetOnly is $[-0.0224,\,0.0074]$.
 
These controls probe matching, online source use, and sequence mixing separately. None of these controls detects an advantage, indicating that cross-domain information is difficult to transfer at the user level through sequence mixing of the same user, but inference-time removal does not undo source information learned in the fitted parameters. With respect to semantic matching, correct item semantics remove the interference introduced by shuffled semantics, yet the net gain over the setting without source-domain information remains undetectable; semantic permutation has a weak negative effect in the mixed-sequence channel, with a confidence interval that excludes zero. The unadjusted results suggest some sensitivity to semantic correspondence in the mixed-sequence channel. The effect falls short of statistical significance after Holm correction. Corrupting semantic inputs can introduce interference, so this contrast alone cannot identify the size of useful transfer. Nor does significance in one channel and nonsignificance in another establish a difference between channel effects; that would require a direct comparison of the effects themselves.
\begin{table}[H]
\centering
\caption{Dataset 1: Mixed-Sequence Channel Results}
\label{tab:mix-1}
\scriptsize
\setlength{\tabcolsep}{3pt}
\resizebox{\linewidth}{!}{%
\begin{tabular}{lrrrrrrrrrr}
\toprule
Model & Recall@10 & NDCG@10 & \shortstack[r]{Group 1\\Recall@10} & \shortstack[r]{Group 1\\NDCG@10} & \shortstack[r]{Group 2\\Recall@10} & \shortstack[r]{Group 2\\NDCG@10} & \shortstack[r]{With source\\Recall@10} & \shortstack[r]{With source\\NDCG@10} & \shortstack[r]{Without source\\Recall@10} & \shortstack[r]{Without source\\NDCG@10} \\
\midrule
LLM4CDSR & 0.3966 $\pm$ 0.0071 & 0.2105 $\pm$ 0.0078 & 0.3869 $\pm$ 0.0100 & 0.2050 $\pm$ 0.0068 & 0.4773 $\pm$ 0.0272 & 0.2560 $\pm$ 0.0204 & 0.3832 $\pm$ 0.0078 & 0.2062 $\pm$ 0.0068 & 0.4124 $\pm$ 0.0095 & 0.2155 $\pm$ 0.0096 \\
LLM4CDSR-w/o Profile & 0.3939 $\pm$ 0.0066 & 0.2054 $\pm$ 0.0041 & 0.3847 $\pm$ 0.0026 & 0.2005 $\pm$ 0.0031 & 0.4712 $\pm$ 0.0450 & 0.2471 $\pm$ 0.0176 & 0.3854 $\pm$ 0.0053 & 0.2022 $\pm$ 0.0033 & 0.4040 $\pm$ 0.0148 & 0.2092 $\pm$ 0.0057 \\
LLM4CDSR-TargetOnly & 0.3855 $\pm$ 0.0030 & 0.2043 $\pm$ 0.0030 & 0.3729 $\pm$ 0.0037 & 0.1971 $\pm$ 0.0038 & 0.4908 $\pm$ 0.0189 & 0.2643 $\pm$ 0.0052 & 0.3764 $\pm$ 0.0048 & 0.2046 $\pm$ 0.0019 & 0.3963 $\pm$ 0.0098 & 0.2040 $\pm$ 0.0066 \\
LLM4CDSR-ShufUser & 0.3892 $\pm$ 0.0141 & 0.2057 $\pm$ 0.0073 & 0.3779 $\pm$ 0.0157 & 0.1997 $\pm$ 0.0085 & 0.4834 $\pm$ 0.0118 & 0.2557 $\pm$ 0.0101 & 0.3728 $\pm$ 0.0113 & 0.2018 $\pm$ 0.0077 & 0.4086 $\pm$ 0.0209 & 0.2104 $\pm$ 0.0083 \\
LLM4CDSR-NoSrc-at-Test & 0.3989 $\pm$ 0.0084 & 0.2126 $\pm$ 0.0093 & 0.3904 $\pm$ 0.0102 & 0.2073 $\pm$ 0.0083 & 0.4699 $\pm$ 0.0299 & 0.2564 $\pm$ 0.0200 & 0.3876 $\pm$ 0.0084 & 0.2101 $\pm$ 0.0095 & 0.4124 $\pm$ 0.0095 & 0.2155 $\pm$ 0.0096 \\
LLM4CDSR-AuxOnly & 0.3966 $\pm$ 0.0097 & 0.2116 $\pm$ 0.0015 & 0.3892 $\pm$ 0.0110 & 0.2074 $\pm$ 0.0028 & 0.4577 $\pm$ 0.0197 & 0.2465 $\pm$ 0.0105 & 0.3842 $\pm$ 0.0158 & 0.2084 $\pm$ 0.0076 & 0.4112 $\pm$ 0.0102 & 0.2154 $\pm$ 0.0059 \\
LLM4CDSR-ShufItem & 0.3781 $\pm$ 0.0066 & 0.1987 $\pm$ 0.0044 & 0.3690 $\pm$ 0.0064 & 0.1943 $\pm$ 0.0040 & 0.4540 $\pm$ 0.0230 & 0.2358 $\pm$ 0.0172 & 0.3694 $\pm$ 0.0099 & 0.1975 $\pm$ 0.0069 & 0.3885 $\pm$ 0.0074 & 0.2002 $\pm$ 0.0026 \\
\bottomrule
\end{tabular}
}
\end{table}

\begin{table}[H]
\centering
\caption{Dataset 2: Mixed-Sequence Channel Results}
\label{tab:mix-2}
\scriptsize
\setlength{\tabcolsep}{3pt}
\resizebox{\linewidth}{!}{%
\begin{tabular}{lrrrrrrrrrr}
\toprule
Model & Recall@10 & NDCG@10 & \shortstack[r]{Group 1\\Recall@10} & \shortstack[r]{Group 1\\NDCG@10} & \shortstack[r]{Group 2\\Recall@10} & \shortstack[r]{Group 2\\NDCG@10} & \shortstack[r]{With source\\Recall@10} & \shortstack[r]{With source\\NDCG@10} & \shortstack[r]{Without source\\Recall@10} & \shortstack[r]{Without source\\NDCG@10} \\
\midrule
LLM4CDSR & 0.3867 $\pm$ 0.0057 & 0.1957 $\pm$ 0.0055 & 0.3752 $\pm$ 0.0037 & 0.1855 $\pm$ 0.0044 & 0.4286 $\pm$ 0.0196 & 0.2327 $\pm$ 0.0103 & 0.3672 $\pm$ 0.0095 & 0.1843 $\pm$ 0.0057 & 0.4030 $\pm$ 0.0066 & 0.2051 $\pm$ 0.0071 \\
LLM4CDSR-w/o Profile & 0.3765 $\pm$ 0.0145 & 0.1932 $\pm$ 0.0086 & 0.3605 $\pm$ 0.0164 & 0.1821 $\pm$ 0.0087 & 0.4348 $\pm$ 0.0193 & 0.2335 $\pm$ 0.0125 & 0.3533 $\pm$ 0.0240 & 0.1785 $\pm$ 0.0131 & 0.3958 $\pm$ 0.0090 & 0.2055 $\pm$ 0.0067 \\
LLM4CDSR-TargetOnly & 0.4110 $\pm$ 0.0129 & 0.2133 $\pm$ 0.0055 & 0.3932 $\pm$ 0.0150 & 0.1986 $\pm$ 0.0067 & 0.4758 $\pm$ 0.0071 & 0.2666 $\pm$ 0.0064 & 0.3970 $\pm$ 0.0138 & 0.2101 $\pm$ 0.0054 & 0.4226 $\pm$ 0.0134 & 0.2160 $\pm$ 0.0061 \\
LLM4CDSR-ShufUser & 0.3848 $\pm$ 0.0099 & 0.1994 $\pm$ 0.0072 & 0.3716 $\pm$ 0.0136 & 0.1878 $\pm$ 0.0073 & 0.4329 $\pm$ 0.0179 & 0.2416 $\pm$ 0.0093 & 0.3610 $\pm$ 0.0107 & 0.1846 $\pm$ 0.0104 & 0.4046 $\pm$ 0.0105 & 0.2117 $\pm$ 0.0049 \\
LLM4CDSR-NoSrc-at-Test & 0.3926 $\pm$ 0.0046 & 0.1986 $\pm$ 0.0050 & 0.3774 $\pm$ 0.0043 & 0.1862 $\pm$ 0.0040 & 0.4478 $\pm$ 0.0202 & 0.2439 $\pm$ 0.0098 & 0.3802 $\pm$ 0.0063 & 0.1908 $\pm$ 0.0031 & 0.4030 $\pm$ 0.0066 & 0.2051 $\pm$ 0.0071 \\
LLM4CDSR-AuxOnly & 0.3899 $\pm$ 0.0124 & 0.2009 $\pm$ 0.0062 & 0.3760 $\pm$ 0.0110 & 0.1891 $\pm$ 0.0071 & 0.4404 $\pm$ 0.0247 & 0.2438 $\pm$ 0.0108 & 0.3728 $\pm$ 0.0120 & 0.1907 $\pm$ 0.0083 & 0.4042 $\pm$ 0.0150 & 0.2095 $\pm$ 0.0050 \\
\bottomrule
\end{tabular}
}
\end{table}

\begin{table}[H]
\centering
\caption{Dataset 3: Mixed-Sequence Channel Results}
\label{tab:mix-3}
\scriptsize
\setlength{\tabcolsep}{3pt}
\resizebox{\linewidth}{!}{%
\begin{tabular}{lrrrrrrrrrr}
\toprule
Model & Recall@10 & NDCG@10 & \shortstack[r]{Group 1\\Recall@10} & \shortstack[r]{Group 1\\NDCG@10} & \shortstack[r]{Group 2\\Recall@10} & \shortstack[r]{Group 2\\NDCG@10} & \shortstack[r]{With source\\Recall@10} & \shortstack[r]{With source\\NDCG@10} & \shortstack[r]{Without source\\Recall@10} & \shortstack[r]{Without source\\NDCG@10} \\
\midrule
LLM4CDSR & 0.2886 $\pm$ 0.0069 & 0.1472 $\pm$ 0.0031 & 0.2284 $\pm$ 0.0059 & 0.1134 $\pm$ 0.0026 & 0.3610 $\pm$ 0.0091 & 0.1879 $\pm$ 0.0041 & 0.2842 $\pm$ 0.0071 & 0.1438 $\pm$ 0.0031 & 0.2954 $\pm$ 0.0069 & 0.1524 $\pm$ 0.0034 \\
LLM4CDSR-w/o Profile & 0.2924 $\pm$ 0.0043 & 0.1492 $\pm$ 0.0014 & 0.2339 $\pm$ 0.0038 & 0.1150 $\pm$ 0.0014 & 0.3627 $\pm$ 0.0056 & 0.1902 $\pm$ 0.0021 & 0.2841 $\pm$ 0.0032 & 0.1440 $\pm$ 0.0015 & 0.3051 $\pm$ 0.0061 & 0.1571 $\pm$ 0.0020 \\
LLM4CDSR-TargetOnly & 0.2921 $\pm$ 0.0023 & 0.1489 $\pm$ 0.0016 & 0.2312 $\pm$ 0.0031 & 0.1141 $\pm$ 0.0023 & 0.3653 $\pm$ 0.0035 & 0.1909 $\pm$ 0.0017 & 0.2882 $\pm$ 0.0021 & 0.1464 $\pm$ 0.0013 & 0.2982 $\pm$ 0.0029 & 0.1527 $\pm$ 0.0027 \\
LLM4CDSR-ShufUser & 0.2857 $\pm$ 0.0038 & 0.1453 $\pm$ 0.0020 & 0.2297 $\pm$ 0.0024 & 0.1126 $\pm$ 0.0021 & 0.3530 $\pm$ 0.0060 & 0.1846 $\pm$ 0.0020 & 0.2794 $\pm$ 0.0064 & 0.1413 $\pm$ 0.0025 & 0.2953 $\pm$ 0.0052 & 0.1514 $\pm$ 0.0032 \\
LLM4CDSR-NoSrc-at-Test & 0.2863 $\pm$ 0.0065 & 0.1468 $\pm$ 0.0027 & 0.2286 $\pm$ 0.0065 & 0.1136 $\pm$ 0.0029 & 0.3557 $\pm$ 0.0072 & 0.1869 $\pm$ 0.0034 & 0.2804 $\pm$ 0.0066 & 0.1432 $\pm$ 0.0026 & 0.2954 $\pm$ 0.0069 & 0.1524 $\pm$ 0.0034 \\
LLM4CDSR-AuxOnly & 0.2833 $\pm$ 0.0047 & 0.1447 $\pm$ 0.0022 & 0.2268 $\pm$ 0.0026 & 0.1116 $\pm$ 0.0007 & 0.3513 $\pm$ 0.0078 & 0.1845 $\pm$ 0.0043 & 0.2773 $\pm$ 0.0071 & 0.1410 $\pm$ 0.0030 & 0.2926 $\pm$ 0.0029 & 0.1504 $\pm$ 0.0014 \\
\bottomrule
\end{tabular}
}
\end{table}

\subsection{Robustness Checks}\label{sec:robustness-checks}

\subsubsection{Popularity-Matched Negatives}

\begin{table}[H]
\centering
\caption{Dataset 1: Results with Popularity-Matched Negatives}
\label{tab:bucket-overall}
\scriptsize
\setlength{\tabcolsep}{3pt}
\resizebox{\linewidth}{!}{%
\begin{tabular}{lrrrrrrrrrr}
\toprule
Model & Recall@10 & NDCG@10 & \shortstack[r]{Group 1\\Recall@10} & \shortstack[r]{Group 1\\NDCG@10} & \shortstack[r]{Group 2\\Recall@10} & \shortstack[r]{Group 2\\NDCG@10} & \shortstack[r]{With source\\Recall@10} & \shortstack[r]{With source\\NDCG@10} & \shortstack[r]{Without source\\Recall@10} & \shortstack[r]{Without source\\NDCG@10} \\
\midrule
Pop & 0.0954 & 0.0432 & 0.0959 & 0.0435 & 0.0918 & 0.0400 & 0.0954 & 0.0432 & 0.0955 & 0.0431 \\
Random & 0.1000 & 0.0454 & 0.1000 & 0.0454 & 0.1000 & 0.0454 & 0.1000 & 0.0454 & 0.1000 & 0.0454 \\
InvPop & 0.1130 & 0.0535 & 0.1171 & 0.0556 & 0.0785 & 0.0357 & 0.1137 & 0.0543 & 0.1122 & 0.0526 \\
SASRec & 0.3357 $\pm$ 0.0088 & 0.1959 $\pm$ 0.0031 & 0.3313 $\pm$ 0.0070 & 0.1952 $\pm$ 0.0035 & 0.3730 $\pm$ 0.0311 & 0.2019 $\pm$ 0.0168 & 0.3147 $\pm$ 0.0143 & 0.1845 $\pm$ 0.0032 & 0.3606 $\pm$ 0.0068 & 0.2094 $\pm$ 0.0053 \\
LLM-SA & 0.4008 $\pm$ 0.0073 & 0.2092 $\pm$ 0.0038 & 0.3973 $\pm$ 0.0102 & 0.2084 $\pm$ 0.0032 & 0.4294 $\pm$ 0.0264 & 0.2161 $\pm$ 0.0131 & 0.3779 $\pm$ 0.0111 & 0.1996 $\pm$ 0.0069 & 0.4279 $\pm$ 0.0190 & 0.2206 $\pm$ 0.0067 \\
LLM4CDSR & 0.4532 $\pm$ 0.0076 & 0.2517 $\pm$ 0.0052 & 0.4514 $\pm$ 0.0125 & 0.2512 $\pm$ 0.0038 & 0.4687 $\pm$ 0.0357 & 0.2558 $\pm$ 0.0207 & 0.4360 $\pm$ 0.0118 & 0.2442 $\pm$ 0.0071 & 0.4735 $\pm$ 0.0111 & 0.2606 $\pm$ 0.0076 \\
LLM4CDSR-TargetOnly & 0.4500 $\pm$ 0.0098 & 0.2529 $\pm$ 0.0042 & 0.4463 $\pm$ 0.0093 & 0.2500 $\pm$ 0.0049 & 0.4810 $\pm$ 0.0211 & 0.2774 $\pm$ 0.0124 & 0.4399 $\pm$ 0.0157 & 0.2523 $\pm$ 0.0060 & 0.4621 $\pm$ 0.0087 & 0.2537 $\pm$ 0.0069 \\
LLM-S4C-Target-WD & 0.4375 $\pm$ 0.0062 & 0.2414 $\pm$ 0.0037 & 0.4354 $\pm$ 0.0060 & 0.2408 $\pm$ 0.0038 & 0.4546 $\pm$ 0.0179 & 0.2465 $\pm$ 0.0138 & 0.4112 $\pm$ 0.0085 & 0.2294 $\pm$ 0.0055 & 0.4685 $\pm$ 0.0110 & 0.2556 $\pm$ 0.0069 \\
LLM-SA-Adapter & 0.4351 $\pm$ 0.0132 & 0.2319 $\pm$ 0.0063 & 0.4320 $\pm$ 0.0124 & 0.2308 $\pm$ 0.0077 & 0.4614 $\pm$ 0.0227 & 0.2410 $\pm$ 0.0107 & 0.4090 $\pm$ 0.0091 & 0.2157 $\pm$ 0.0050 & 0.4661 $\pm$ 0.0235 & 0.2512 $\pm$ 0.0100 \\
LLM-S4C & 0.4349 $\pm$ 0.0131 & 0.2424 $\pm$ 0.0083 & 0.4303 $\pm$ 0.0130 & 0.2397 $\pm$ 0.0088 & 0.4730 $\pm$ 0.0238 & 0.2649 $\pm$ 0.0122 & 0.4094 $\pm$ 0.0181 & 0.2339 $\pm$ 0.0098 & 0.4651 $\pm$ 0.0145 & 0.2524 $\pm$ 0.0089 \\
LLM-SA-ShufItem & 0.4298 $\pm$ 0.0151 & 0.2282 $\pm$ 0.0077 & 0.4261 $\pm$ 0.0161 & 0.2268 $\pm$ 0.0088 & 0.4601 $\pm$ 0.0230 & 0.2397 $\pm$ 0.0047 & 0.4061 $\pm$ 0.0150 & 0.2141 $\pm$ 0.0024 & 0.4578 $\pm$ 0.0276 & 0.2449 $\pm$ 0.0147 \\
LLM-S4C-TargetOnly & 0.4286 $\pm$ 0.0091 & 0.2383 $\pm$ 0.0074 & 0.4262 $\pm$ 0.0090 & 0.2371 $\pm$ 0.0080 & 0.4485 $\pm$ 0.0298 & 0.2480 $\pm$ 0.0121 & 0.4005 $\pm$ 0.0076 & 0.2268 $\pm$ 0.0064 & 0.4618 $\pm$ 0.0187 & 0.2519 $\pm$ 0.0121 \\
LLM-S4C-ShufUser & 0.4275 $\pm$ 0.0079 & 0.2412 $\pm$ 0.0057 & 0.4231 $\pm$ 0.0101 & 0.2387 $\pm$ 0.0067 & 0.4644 $\pm$ 0.0210 & 0.2618 $\pm$ 0.0145 & 0.3978 $\pm$ 0.0103 & 0.2288 $\pm$ 0.0061 & 0.4626 $\pm$ 0.0107 & 0.2559 $\pm$ 0.0075 \\
LLM-ESR & 0.4269 $\pm$ 0.0121 & 0.2328 $\pm$ 0.0107 & 0.4286 $\pm$ 0.0141 & 0.2350 $\pm$ 0.0123 & 0.4123 $\pm$ 0.0159 & 0.2143 $\pm$ 0.0113 & 0.4138 $\pm$ 0.0105 & 0.2252 $\pm$ 0.0111 & 0.4422 $\pm$ 0.0191 & 0.2419 $\pm$ 0.0140 \\
LLM-SA-TargetOnly & 0.4216 $\pm$ 0.0050 & 0.2300 $\pm$ 0.0087 & 0.4177 $\pm$ 0.0062 & 0.2286 $\pm$ 0.0088 & 0.4540 $\pm$ 0.0330 & 0.2419 $\pm$ 0.0087 & 0.3949 $\pm$ 0.0158 & 0.2198 $\pm$ 0.0108 & 0.4531 $\pm$ 0.0159 & 0.2421 $\pm$ 0.0114 \\
\bottomrule
\end{tabular}
}
\par\smallskip\noindent{\footnotesize\textit{Note.} Results for LLM-S4C, LLM-S4C-ShufUser, LLM-S4C-TargetOnly, and LLM-S4C-Target-WD are averaged over 10 random seeds. Results for the other baselines are averaged over five random seeds.}\par
\end{table}

\begin{table}[H]
\centering
\caption{Dataset 1: Paired Bootstrap Tests with Popularity-Matched Negatives}
\label{tab:bucket-bootstrap}
\scriptsize
\setlength{\tabcolsep}{3pt}
\resizebox{\linewidth}{!}{%
\begin{tabular}{lrrrrrrrr}
\toprule
Comparison & $\Delta$Recall@10 & 95\% bootstrap CI & Raw $p$ & \shortstack[r]{Holm-adjusted\\$p$-value}  & $\Delta$NDCG@10 & 95\% bootstrap CI & Raw $p$ & \shortstack[r]{Holm-adjusted\\$p$-value}  \\
\midrule
LLM-SA \& LLM4CDSR-TargetOnly & -0.0492 & [-0.0730, -0.0263] & 0.0001 & 0.0010 & -0.0437 & [-0.0583, -0.0297] & 0.0001 & 0.0010 \\
LLM-SA \& LLM-SA-TargetOnly & -0.0208 & [-0.0405, -0.0016] & 0.0366 & 0.2196 & -0.0208 & [-0.0347, -0.0074] & 0.0034 & 0.0238 \\
LLM-SA \& LLM4CDSR & -0.0524 & [-0.0753, -0.0299] & 0.0001 & 0.0010 & -0.0425 & [-0.0572, -0.0281] & 0.0001 & 0.0010 \\
LLM-SA \& SASRec & 0.0650 & [0.0414, 0.0900] & 0.0001 & 0.0010 & 0.0133 & [-0.0024, 0.0293] & 0.1010 & 0.5049 \\
LLM-SA-ShufItem \& LLM-SA-Adapter & -0.0054 & [-0.0268, 0.0152] & 0.6016 & 1.0000 & -0.0037 & [-0.0153, 0.0075] & 0.4940 & 1.0000 \\
LLM-S4C \& LLM-SA-TargetOnly & 0.0133 & [-0.0019, 0.0281] & 0.0832 & 0.4160 & 0.0124 & [0.0011, 0.0234] & 0.0308 & 0.1848 \\
LLM4CDSR \& LLM4CDSR-TargetOnly & 0.0032 & [-0.0143, 0.0210] & 0.7207 & 1.0000 & -0.0012 & [-0.0123, 0.0093] & 0.8155 & 1.0000 \\
LLM-SA \& LLM-SA-Adapter & -0.0344 & [-0.0545, -0.0142] & 0.0020 & 0.0140 & -0.0227 & [-0.0350, -0.0106] & 0.0003 & 0.0024 \\
LLM-S4C \& LLM-S4C-ShufUser & 0.0074 & [-0.0064, 0.0210] & 0.2755 & 1.0000 & 0.0012 & [-0.0074, 0.0095] & 0.7794 & 1.0000 \\
LLM-S4C \& LLM-S4C-TargetOnly & 0.0063 & [-0.0074, 0.0200] & 0.3576 & 1.0000 & 0.0041 & [-0.0046, 0.0130] & 0.3529 & 1.0000 \\
\bottomrule
\end{tabular}
}
\end{table}

Tables~\ref{tab:bucket-overall} and~\ref{tab:bucket-bootstrap} report the results with popularity-matched negatives under the random split on Dataset~1. The Recall@10 difference has a confidence interval of $[-0.0143,\,0.0210]$ for LLM4CDSR minus LLM4CDSR-TargetOnly and $[-0.0074,\,0.0200]$ for LLM-S4C minus LLM-S4C-TargetOnly. Matching candidate popularity tests sensitivity to candidate construction within a sampled ranking evaluation. The limitations of sampled ranking metrics identified by Krichene and Rendle~\cite{ref43} remain relevant.

\subsubsection{Chronological Split}\label{sec:chronological-evidence}

To test whether the findings on cross-domain gains hold when training interactions occur before the evaluation targets, we evaluate the models on Dataset~1 using a chronological split. The split contains 11,904 training samples, 1,273 validation samples, and 1,542 test samples from 496 test users (Table~\ref{tab:chrono-results}). Under this split, LLM-SA attains a Recall@10 of 0.2031, compared with 0.0751 for SASRec. This chronological evaluation includes a substantial cold-start component: of the evaluation samples, 52.5\% come from users without positive target-domain feedback before $t_1$. Notably, the ID embeddings of items that first appear after $t_1$ remain untrained in SASRec. LLM-based models can score these items using their text representations. As a result, the performance advantage of LLM-SA over SASRec increases under this chronological split, as expected.
 
We compare LLM4CDSR with LLM-SA for the overall gain and with LLM4CDSR-TargetOnly for the added gain from source-domain data. The corresponding values are 0.2140 for LLM-S4C, 0.2233 for LLM4CDSR, and 0.2252 for LLM4CDSR-TargetOnly. Thus, the cross-domain architecture can improve over the basic LLM-SA comparator without demonstrating an additional benefit over its own target-only counterpart. For LLM4CDSR minus LLM4CDSR-TargetOnly, the Recall@10 difference is $-0.18$ percentage points, with a 95\% interval of $[-0.0171,\,0.0132]$ (Table~\ref{tab:chrono-bootstrap}). With popularity-matched negatives, the interval is $[-0.0136,\,0.0139]$ (Table~\ref{tab:chrono-bucket-bootstrap}). Both intervals include zero and meaningful effects in either direction.

\begin{figure}[!htbp]
\centering
\includegraphics[width=0.95\linewidth]{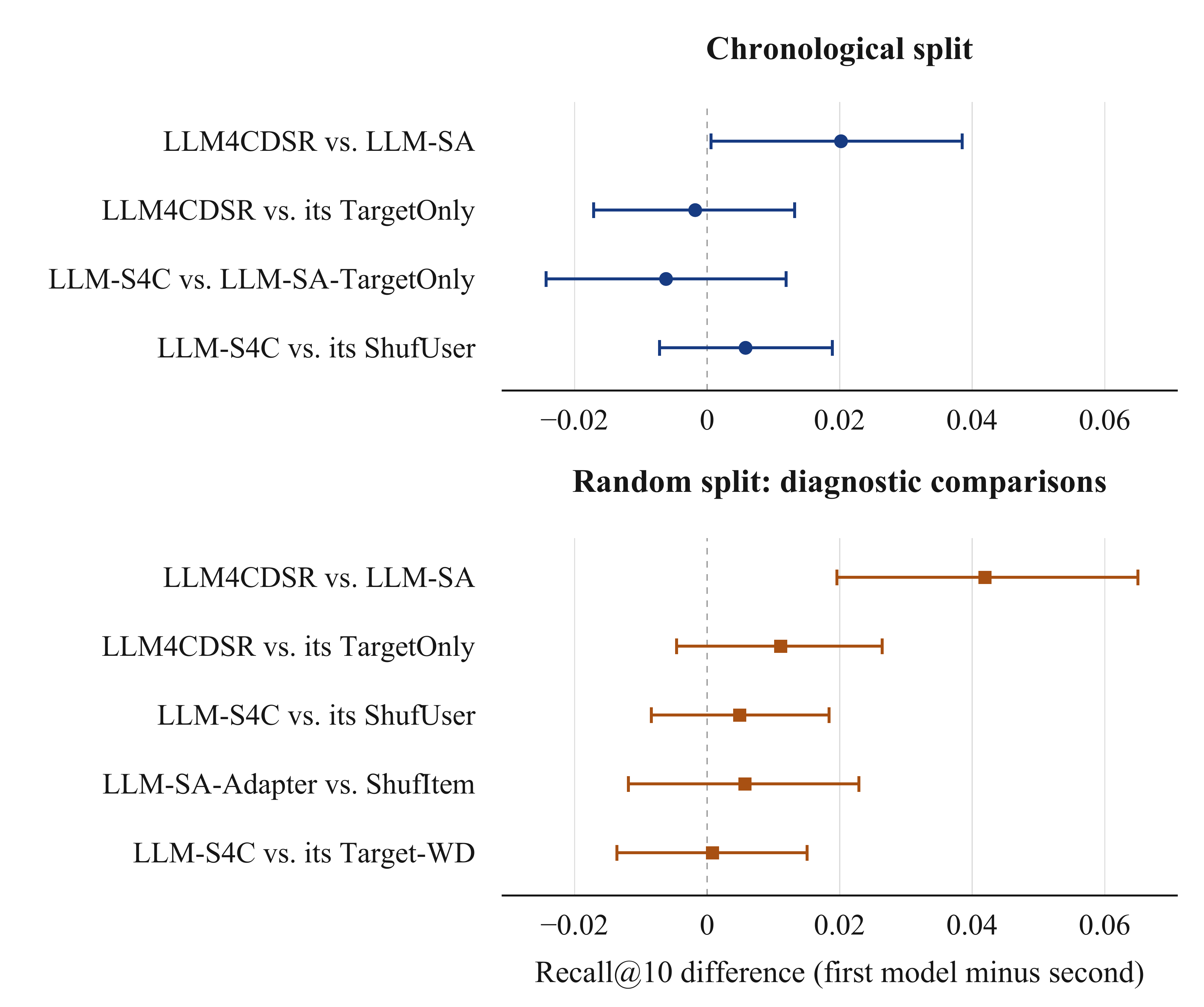}
\caption{Selected Recall@10 differences on Dataset~1 under the chronological and random splits, both with random negatives. Points show the first model's score minus the second model's score. Horizontal bars show 95\% paired user-cluster bootstrap confidence intervals.}
\Description{Two panels show selected Recall at 10 differences for the chronological and random splits. In both panels, the confidence interval for LLM4CDSR minus LLM-SA lies entirely above zero, and the other intervals include zero.}
\label{fig:diagnostic-differences}
\end{figure}

For LLM-S4C, the intervals for the comparison with LLM-SA-TargetOnly also span zero under both negative sampling settings. The same holds for the comparison between correct and permuted user matching. This is consistent with the main experiments, where we observe no consistent Recall@10 gain over the target-only controls. These results do not detect an additional benefit in the comparisons. They do not establish the absence of transferable information. Figure~\ref{fig:diagnostic-differences} summarizes selected differences. Appendix~\ref{app:chronological-split} provides the full splitting protocol and results.

\subsection{Implementation Sensitivity}\label{sec:implementation-sensitivity}

We further perform a sensitivity analysis of the LLM4CDSR and LLM-ESR baselines. The implementation experiments reveal changes comparable to the cross-domain increments (Table~\ref{tab:sensitivity-1}). On Dataset~1, LLM4CDSR-TargetOnly achieves a Recall@10 of 0.3436 with the 100-epoch configuration (Table~\ref{tab:sensitivity-1}) and 0.3855 with the step-based configuration (Table~\ref{tab:compact-main}), a difference of 4.19 percentage points. We therefore align the training budget in the main experiments by keeping the early stopping rules and the maximum number of training steps consistent with the original training configuration for the dataset. At evaluation time the target item is excluded from the input sequence, so the test protocol itself involves no information leakage; during training, supervision is likewise applied only at the final position. Against this setting, enabling a causal attention mask lowers LLM4CDSR Recall@10 by 2.55 percentage points, freezing domain-specific item embeddings lowers it by 2.70 percentage points, and changing batch size to 128 lowers it by 3.23 percentage points. These comparisons show that training and architecture settings can materially change baseline strength. They do not establish that a particular masking choice is universally preferable: temporal validity depends on which tokens and prediction targets are visible in the actual training objective.

On Dataset~3, our single-seed analysis of the LLM-ESR scoring branches gives Recall@10 of 0.1568 for its ID branch and 0.2672 for its semantic branch. The ID branch computes dot-product similarity between the user sequence representation from the ID view and the candidate item ID embeddings; the LLM branch scores candidates using the user sequence representation from the LLM view together with LLM item representations transformed by the adapter, and the original model obtains the final score by directly adding the outputs of the two branches. Freezing item ID embeddings improves the full model by 2.58 percentage points in this experiment. On Dataset~1, the Recall@10 gain of LLM-ESR over LLM-SA increases from 0.38 percentage points with random negatives to 2.61 percentage points with popularity-matched negatives. This motivates checking branch balance and optimization. The semantic view also has limited modeling capacity on this dataset; a single-seed branch result does not by itself show that the ID branch causes popularity bias or suppresses semantic information in general.

\begin{table}[H]
\centering
\caption{Sensitivity Analysis of LLM4CDSR and LLM-ESR}
\label{tab:sensitivity-1}
\scriptsize
\setlength{\tabcolsep}{3pt}
\resizebox{\linewidth}{!}{%
\begin{tabular}{lrrrrrrrrrr}
\toprule
Model & Recall@10 & NDCG@10 & \shortstack[r]{Group 1\\Recall@10} & \shortstack[r]{Group 1\\NDCG@10} & \shortstack[r]{Group 2\\Recall@10} & \shortstack[r]{Group 2\\NDCG@10} & \shortstack[r]{With source\\Recall@10} & \shortstack[r]{With source\\NDCG@10} & \shortstack[r]{Without source\\Recall@10} & \shortstack[r]{Without source\\NDCG@10} \\
\midrule
LLM4CDSR & 0.3966 $\pm$ 0.0071 & 0.2105 $\pm$ 0.0078 & 0.3869 $\pm$ 0.0100 & 0.2050 $\pm$ 0.0068 & 0.4773 $\pm$ 0.0272 & 0.2560 $\pm$ 0.0204 & 0.3832 $\pm$ 0.0078 & 0.2062 $\pm$ 0.0068 & 0.4124 $\pm$ 0.0095 & 0.2155 $\pm$ 0.0096 \\
LLM4CDSR-Freeze & 0.3696 $\pm$ 0.0053 & 0.1957 $\pm$ 0.0028 & 0.3677 $\pm$ 0.0057 & 0.1946 $\pm$ 0.0037 & 0.3845 $\pm$ 0.0128 & 0.2052 $\pm$ 0.0063 & 0.3548 $\pm$ 0.0064 & 0.1896 $\pm$ 0.0055 & 0.3870 $\pm$ 0.0046 & 0.2029 $\pm$ 0.0022 \\
LLM4CDSR-Mask & 0.3711 $\pm$ 0.0049 & 0.1985 $\pm$ 0.0053 & 0.3584 $\pm$ 0.0063 & 0.1916 $\pm$ 0.0053 & 0.4765 $\pm$ 0.0215 & 0.2565 $\pm$ 0.0169 & 0.3487 $\pm$ 0.0061 & 0.1877 $\pm$ 0.0061 & 0.3975 $\pm$ 0.0071 & 0.2113 $\pm$ 0.0084 \\
LLM-ESR-Mask & 0.3581 $\pm$ 0.0093 & 0.1783 $\pm$ 0.0043 & 0.3476 $\pm$ 0.0096 & 0.1737 $\pm$ 0.0042 & 0.4458 $\pm$ 0.0315 & 0.2164 $\pm$ 0.0094 & 0.3499 $\pm$ 0.0147 & 0.1737 $\pm$ 0.0080 & 0.3678 $\pm$ 0.0052 & 0.1837 $\pm$ 0.0023 \\
LLM4CDSR-Batch128 & 0.3643 $\pm$ 0.0061 & 0.1917 $\pm$ 0.0009 & 0.3582 $\pm$ 0.0070 & 0.1881 $\pm$ 0.0009 & 0.4151 $\pm$ 0.0036 & 0.2212 $\pm$ 0.0040 & 0.3487 $\pm$ 0.0172 & 0.1860 $\pm$ 0.0069 & 0.3827 $\pm$ 0.0162 & 0.1984 $\pm$ 0.0084 \\
LLM4CDSR-TargetOnly-Limited & 0.3436 $\pm$ 0.0145 & 0.1671 $\pm$ 0.0092 & 0.3344 $\pm$ 0.0132 & 0.1628 $\pm$ 0.0076 & 0.4208 $\pm$ 0.0290 & 0.2027 $\pm$ 0.0252 & 0.3336 $\pm$ 0.0142 & 0.1640 $\pm$ 0.0102 & 0.3555 $\pm$ 0.0156 & 0.1707 $\pm$ 0.0097 \\
LLM-ESR-Freeze & 0.2586 $\pm$ 0.0027 & 0.1312 $\pm$ 0.0043 & 0.2395 $\pm$ 0.0028 & 0.1207 $\pm$ 0.0035 & 0.2817 $\pm$ 0.0036 & 0.1438 $\pm$ 0.0056 & 0.2521 $\pm$ 0.0013 & 0.1274 $\pm$ 0.0032 & 0.2686 $\pm$ 0.0052 & 0.1368 $\pm$ 0.0062 \\
\bottomrule
\end{tabular}
}
\par\smallskip\noindent{\footnotesize\textit{Note.} Results for LLM4CDSR-Freeze, LLM4CDSR-Mask, LLM-ESR-Mask, and LLM4CDSR-Batch128 are averaged over three random seeds. Results for the other baselines are averaged over five random seeds. LLM-ESR-Freeze is evaluated on Dataset 3. All other results are from Dataset 1.}\par
\end{table}

\subsection{Hyperparameter Sensitivity}\label{sec:hyperparameter-sensitivity}

\begin{figure}[t]
\centering
\begin{minipage}[t]{0.48\linewidth}
  \vspace{0pt}
  \centering
  \includegraphics[width=\linewidth]{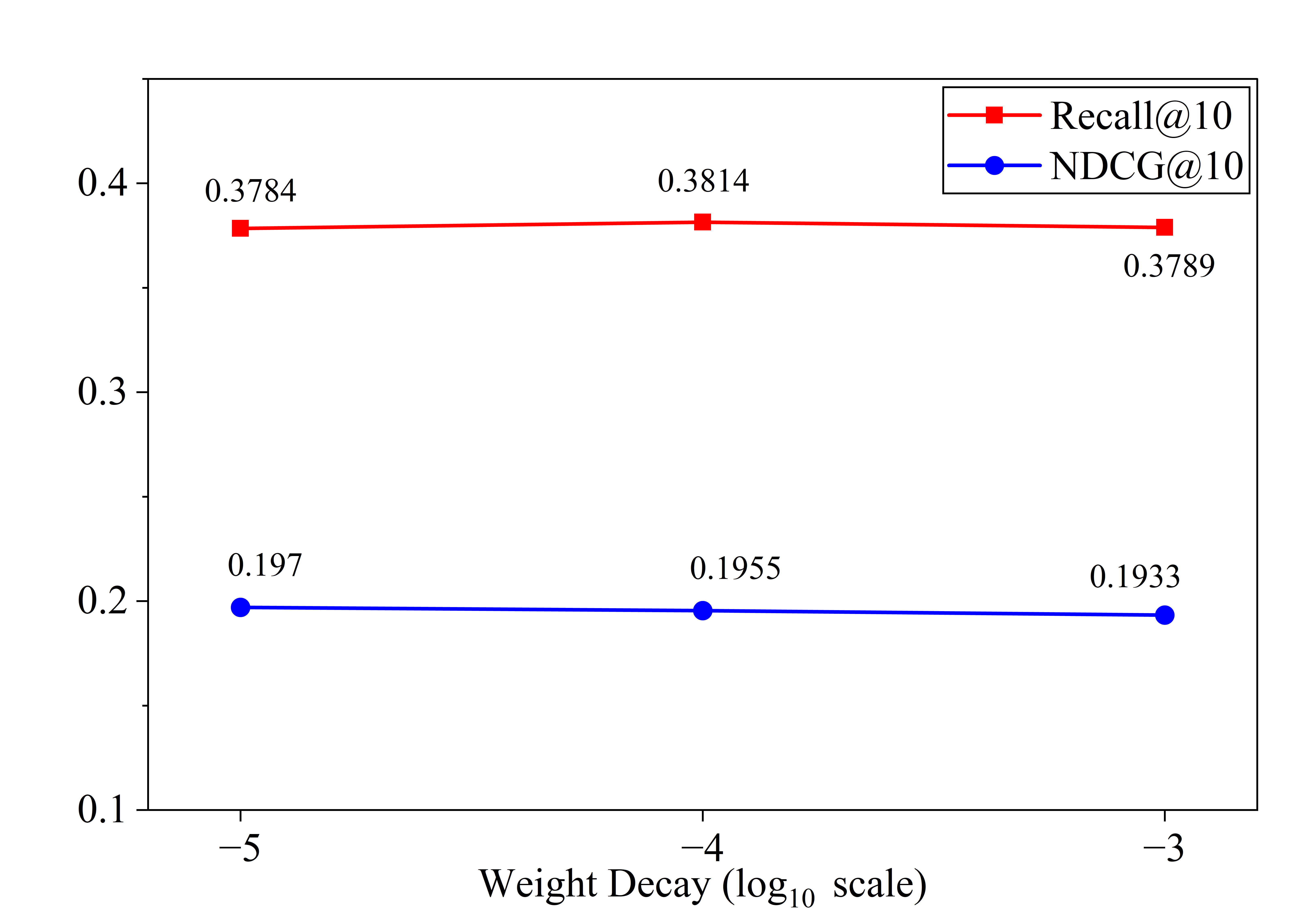}\par\smallskip
  {\small (a) Weight decay.\par}
\end{minipage}\hfill%
\begin{minipage}[t]{0.48\linewidth}
  \vspace{0pt}
  \centering
  \includegraphics[width=\linewidth]{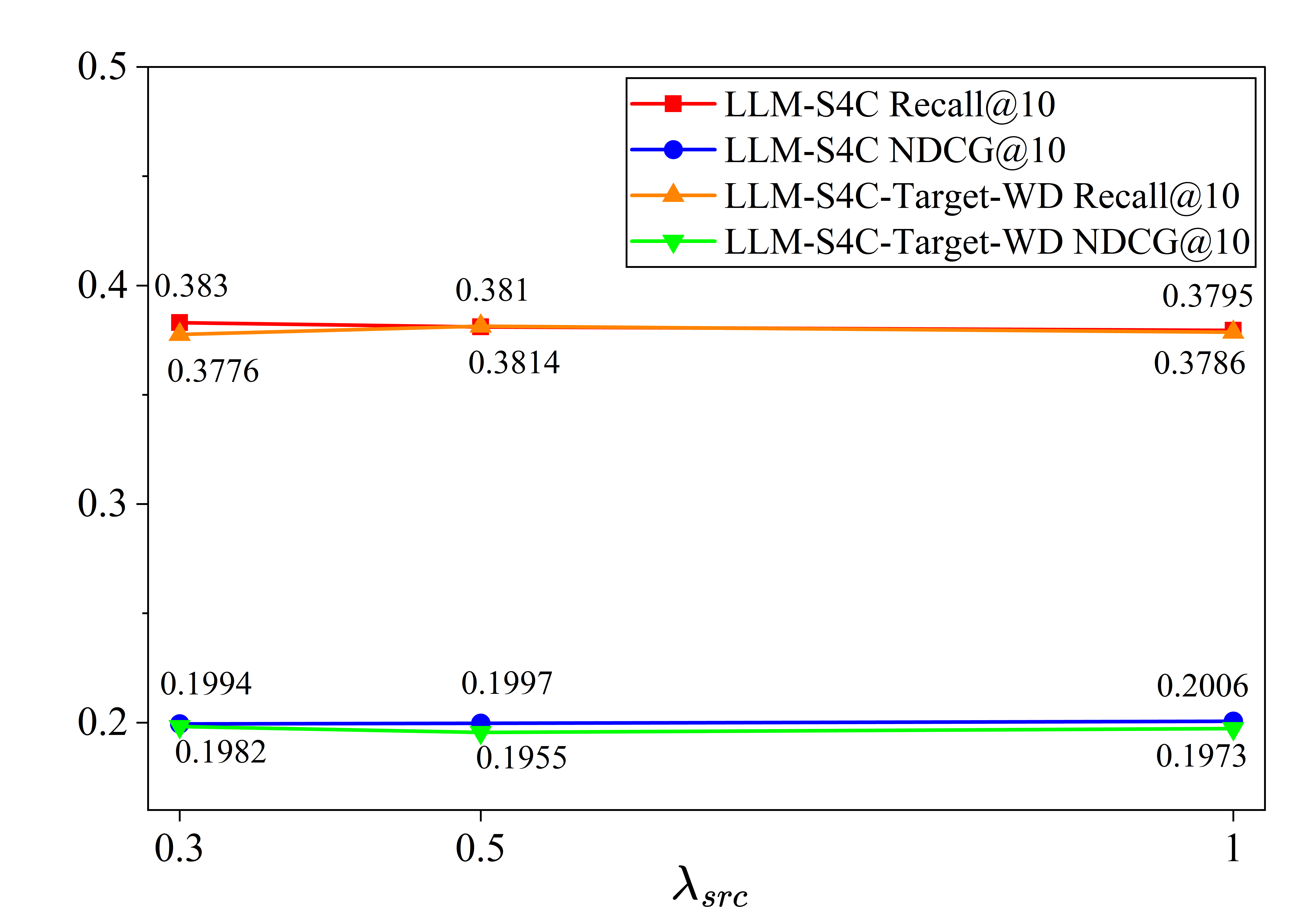}\par\smallskip
  {\small (b) Source-domain loss weight.\par}
\end{minipage}
\caption{Hyperparameter sensitivity on the Dataset~1 validation set. Both panels report Recall@10 and NDCG@10. Panel (a) shows LLM-S4C-Target-WD across weight decay coefficients. Panel (b) shows LLM-S4C and LLM-S4C-Target-WD across source-domain loss weights $\lambda_{\mathrm{src}}$.}
\Description{In panel (a), Recall at 10 and NDCG at 10 vary little across weight decay coefficients of 1e-5, 1e-4, and 1e-3. In panel (b), the two models perform similarly across source-domain loss weights of 0.3, 0.5, and 1.0.}
\label{fig:hyperparameter-sensitivity}
\end{figure}

Using three training seeds and the Dataset 1 validation set, we examine weight decay coefficients $10^{-3}$, $10^{-4}$, and $10^{-5}$ (Figure~\ref{fig:hyperparameter-sensitivity}(a)). The observed metric values vary little over this range; this supports limited sensitivity within the tested grid, not tuning independence. We select a weight decay coefficient of $10^{-4}$ based on validation performance. With this coefficient fixed, Figure~\ref{fig:hyperparameter-sensitivity}(b) compares LLM-S4C and LLM-S4C-Target-WD for $\lambda_{\mathrm{src}}\in\{0.3,0.5,1.0\}$. Their validation means remain close across the tested values. The main LLM-S4C experiments use $\lambda_{\mathrm{src}}=0.5$ on all three datasets. Similar values over this grid do not identify a regularization mechanism or establish statistical equivalence.

\subsection{Available Histories and User Subgroups}\label{sec:transfer-subgroups}

\begingroup
\setlength{\emergencystretch}{1em}

\begin{table}[H]
\centering
\caption{Paired Differences Between LLM-S4C and LLM-SA-TargetOnly by Subgroup}
\label{tab:subgroup-s4c-target}
\scriptsize
\setlength{\tabcolsep}{3pt}
\resizebox{\linewidth}{!}{%
\begin{tabular}{lrrrrr}
\toprule
Subgroup & Samples & $\Delta$Recall@10 & 95\% bootstrap CI & $\Delta$NDCG@10 & 95\% bootstrap CI \\
\midrule
Target-domain history $\leq$3 & 260 & 0.0069 & [-0.0297, 0.0425] & 0.0004 & [-0.0194, 0.0202] \\
Target-domain history 4--10 & 256 & -0.0094 & [-0.0512, 0.0337] & -0.0032 & [-0.0243, 0.0171] \\
Target-domain history $>$10 & 307 & 0.0088 & [-0.0222, 0.0382] & 0.0108 & [-0.0104, 0.0313] \\
Available source-domain items $\leq$3 & 426 & 0.0047 & [-0.0224, 0.0314] & 0.0016 & [-0.0173, 0.0192] \\
Available source-domain items 4--10 & 222 & -0.0072 & [-0.0491, 0.0358] & 0.0038 & [-0.0185, 0.0274] \\
Available source-domain items $>$10 & 175 & 0.0097 & [-0.0378, 0.0538] & 0.0061 & [-0.0183, 0.0305] \\
Earliest evaluation interaction & 268 & -0.0041 & [-0.0504, 0.0430] & -0.0046 & [-0.0286, 0.0181] \\
\bottomrule
\end{tabular}
}
\end{table}

\begin{table}[H]
\centering
\caption{Paired Differences Between LLM4CDSR and LLM4CDSR-NoSrc-at-Test by Subgroup}
\label{tab:subgroup-cdsr-nosrc}
\scriptsize
\setlength{\tabcolsep}{3pt}
\resizebox{\linewidth}{!}{%
\begin{tabular}{lrrrrr}
\toprule
Subgroup & Samples & $\Delta$Recall@10 & 95\% bootstrap CI & $\Delta$NDCG@10 & 95\% bootstrap CI \\
\midrule
Target-domain history $\leq$3 & 260 & -0.0031 & [-0.0306, 0.0242] & -0.0041 & [-0.0194, 0.0110] \\
Target-domain history 4--10 & 256 & -0.0141 & [-0.0400, 0.0110] & -0.0071 & [-0.0214, 0.0060] \\
Target-domain history $>$10 & 307 & 0.0026 & [-0.0152, 0.0185] & -0.0011 & [-0.0089, 0.0060] \\
Available source-domain items $\leq$3 & 426 & 0.0052 & [-0.0092, 0.0209] & 0.0013 & [-0.0062, 0.0084] \\
Available source-domain items 4--10 & 222 & -0.0108 & [-0.0426, 0.0197] & -0.0040 & [-0.0195, 0.0112] \\
Available source-domain items $>$10 & 175 & -0.0194 & [-0.0586, 0.0154] & -0.0165 & [-0.0365, 0.0025] \\
Earliest evaluation interaction & 268 & -0.0164 & [-0.0440, 0.0112] & -0.0141 & [-0.0310, 0.0024] \\
\bottomrule
\end{tabular}
}
\end{table}

\begin{table}[H]
\centering
\caption{Paired Differences Between LLM4CDSR and LLM4CDSR-TargetOnly by Subgroup}
\label{tab:subgroup-cdsr-target}
\scriptsize
\setlength{\tabcolsep}{3pt}
\global\setbox\targetOnlyComparisonTableBox=\hbox{%
\begin{tabular}{lrrrrr}
\toprule
Subgroup & Samples & $\Delta$Recall@10 & 95\% bootstrap CI & $\Delta$NDCG@10 & 95\% bootstrap CI \\
\midrule
Target-domain history $\leq$3 & 260 & 0.0062 & [-0.0328, 0.0448] & -0.0075 & [-0.0328, 0.0165] \\
Target-domain history 4--10 & 256 & 0.0078 & [-0.0327, 0.0492] & 0.0056 & [-0.0197, 0.0305] \\
Target-domain history $>$10 & 307 & 0.0065 & [-0.0264, 0.0390] & 0.0059 & [-0.0114, 0.0241] \\
Available source-domain items $\leq$3 & 426 & 0.0211 & [-0.0096, 0.0546] & 0.0096 & [-0.0075, 0.0267] \\
Available source-domain items 4--10 & 222 & -0.0099 & [-0.0539, 0.0326] & -0.0053 & [-0.0337, 0.0221] \\
Available source-domain items $>$10 & 175 & -0.0069 & [-0.0571, 0.0397] & -0.0093 & [-0.0416, 0.0197] \\
Earliest evaluation interaction & 268 & -0.0097 & [-0.0496, 0.0306] & -0.0088 & [-0.0348, 0.0162] \\
\bottomrule
\end{tabular}
}
\resizebox{\linewidth}{!}{\usebox{\targetOnlyComparisonTableBox}}
\end{table}

For Dataset 1 users with source-domain histories, we examine target-history lengths and available source-item counts of at most 3, 4--10, and above 10, and the earliest evaluation interaction for each user (Appendix~\ref{app:subgroup-results}). The earliest-interaction subset contains 268 samples and has a median target-domain history length of 2.5 interactions. Source-domain histories in this subset are retained without truncation. The Recall@10 intervals are $[-0.0504,\,0.0430]$ for LLM-S4C minus LLM-SA-TargetOnly, $[-0.0496,\,0.0306]$ for LLM4CDSR minus LLM4CDSR-TargetOnly, and $[-0.0440,\,0.0112]$ for LLM4CDSR minus LLM4CDSR-NoSrc-at-Test (Tables~\ref{tab:subgroup-s4c-target}--\ref{tab:subgroup-cdsr-target}). We observe no stronger transfer gains in this subset. Under the chronological split in Appendix~\ref{app:chronological-split}, the Recall@10 interval for LLM4CDSR minus LLM4CDSR-TargetOnly is $[-0.0171,\,0.0132]$ with random negatives (Table~\ref{tab:chrono-bootstrap}). Taken together, these results do not support the explanation that the lack of gains is due to source-domain sequence truncation. The subgroup confidence intervals remain wide, so moderate effects within some user subgroups cannot be ruled out.
\par\endgroup

\section{Discussion}\label{sec:discussion}

The central distinction is between an observed performance gain and evidence for a particular transfer mechanism. Target-only architectures, source-supervision controls, and permutations answer different questions. Gains from a richer target-domain model can weaken an attribution to source information, while a nonzero source-supervision effect need not depend on individual identity matching. Weight decay and auxiliary training may also yield similar predictions through different mechanisms. We therefore interpret the controls jointly, while avoiding an exhaustive partition into preference transfer and regularization. Following the importance threshold defined in Section ~\ref{sec:protocol}, material-level source-domain gains can be excluded in all settings, and the only contrast that attains material in every setting is the Recall@10 gain of the LLM-enhanced baselines over SASRec. On Dataset~1, the roles of user matching (LLM-SA-UserOnly versus LLM-SA-RandUser, and ShufUser control for LLM4CDSR) and source-semantic matching for LLM-S4C and LLM4CDSR, together with source-domain gains between 5\% and 10\% relative to the single-domain counterparts, cannot yet be excluded at the noticeable level. Under both random and popularity-matched negative sampling, LLM-S4C and LLM-S4C-ShufUser are equivalent under the 5\% reference threshold, based on the marginal 95\% interval. At the subgroup level the intervals are too wide, and no subgroup supports a gain at any threshold. Under random negative sampling in all three datasets, the role of source sequences as test input or as a training concatenation can be excluded at the noticeable threshold. Specifically, LLM4CDSR and LLM4CDSR-NoSrc-at-Test are equivalent on all three datasets under the 5\% reference threshold, based on the marginal 95\% interval. Finally, regarding whether weight decay regularization can approximate the gains from source-domain information: LLM-S4C and LLM-S4C-Target-WD are equivalent under the 5\% threshold on Dataset~1; the evidence is insufficient on Dataset~2; and the weight-decay variant yields a noticeable gain on Dataset~3.

Several limits matter for the strength of the evidence. These 5\% and 10\% thresholds follow established conventions in information retrieval rather than being chosen based on interval width, nor were they pre-specified before the experiments. Claims of equivalence are therefore conditional on these chosen margins; nonsignificant tests do not supply them. We also have not validated the diagnostic sensitivity in a setting with a known transferable signal. Positive-control experiments would help determine whether the controls can detect the mechanisms they are intended to probe. 

External validity is limited to three Amazon domain pairs, one base LLM, and the tested implementations. Chronological evidence covers only Dataset 1, whereas the broader random split contains future training interactions. The chronological task itself mixes established and new users and items and retains catalog-based selection decisions. Neither temporal metadata availability nor full-catalog ranking has been comprehensively evaluated. The experiments consequently motivate stronger attribution standards within these settings; they do not show that cross-domain transfer is ineffective across recommendation tasks, dataset sizes, or LLM adaptation strategies.

\section{Conclusion}

We examine whether gains in LLM-enhanced cross-domain sequential recommendation depend on particular source-domain correspondences and inputs. We conduct diagnostic tests on three mainstream representation channels: the item channel, the user channel, and the cross-domain mixed channel. Holding LLM item semantic representations fixed, we design five types of diagnostic controls: identity permutation, semantic permutation, removal of source-domain input at inference, use of source-domain data only for auxiliary training, and regularization-substitution controls.

We conduct experiments on three datasets with different sizes and proportions of overlapping users, and obtain the following findings. First, LLM semantic embeddings are the main driver of performance improvements in long-tail recommendation: across the three datasets, the LLM-enhanced baseline improves over SASRec by \(7.85\)--\(10.40\) percentage points, and this gain likewise holds in long-tail Group~1. Second, most of the point-estimate gains of cross-domain models over LLM-SA can be reproduced by their respective single-domain variants, obtained through target-only training, or setting \(\lambda_{\mathrm{src}}=0\); under the chronological split on Dataset~1, we likewise detect no Recall@10 advantage over the corresponding target-only model in the comparisons we examine. Moreover, our controls do not establish a consistent positive benefit of correct user matching, correct source-domain semantic correspondence, or the source-domain input. Across the studied tasks, the choice of target-only comparator substantially changes the apparent added value of cross-domain modeling. Third, the \(95\%\) upper bound of the source-domain gain does not exceed about \(2.86\) percentage points and, in every setting, lies below the lower bound of the LLM-enhanced baseline gain; this does not constitute an equivalence result, and we do not claim that the source-domain gain is zero. Whether cross-domain data is worth introducing still depends on application cost. Fourth, implementation choices change metrics by amounts comparable to the cross-domain increments, and insufficient training can produce even larger differences: merely specifying the training budget in epochs rather than training steps changes the metric by \(4.19\) percentage points for the same model, which can easily mislead judgments of model quality.

Taken together, LLM-SA outperforms SASRec on Recall@10, and this gain is material in every setting. By contrast, material-level cross-domain gains over single-domain variants are excluded in every setting. Moreover, our controls reveal no consistent dependence of the gain on correct cross-domain user pairing or on the correspondence between source-domain item semantics and interactions. We can, however, rule out noticeable-level contributions from source-domain information at inference and source-sequence concatenation across all three datasets, while noting that inference-time removal cannot undo source-domain information learned during training. Whether the source domain contributes any gain at all, where the cross-domain gain originates, whether cross-domain preference transfer actually occurs, and to what extent the gain holds across datasets of different sizes all remain unresolved. Performance improvements should therefore be accompanied by matched controls, explicit temporal protocols, and uncertainty estimates appropriate to the dependence in the data before being attributed to transferable preferences.

\bibliographystyle{ACM-Reference-Format}
\bibliography{references}

\appendix

\section{Chronological Protocol and Full Results}\label{app:chronological-split}

For Dataset 1, $t_1$ and $t_2$ are the 70\% and 85\% quantiles of long-tail target-interaction timestamps, corresponding to 2014-07-15 00:00:00 and 2015-09-17 12:00:00. Target-domain training uses interactions before $t_1$; long-tail validation and test targets fall between $t_1$ and $t_2$ and after $t_2$, respectively. Popular-item interactions after $t_1$ are excluded from training but retained in histories when they precede the prediction target. Source training records are restricted both by the global cutoff $t_1$ and by each user's earliest target validation/test interaction. Source interactions after $t_1$ may be used in later evaluation histories, subject to the same prediction-time ordering. At inference, we set the user embedding to the zero vector for users with no target-domain training sequence.

In the chronological split, we apply time cutoffs to the interaction records used for training and retain only interactions that precede the prediction target in each evaluation history. We carry forward the item catalog and item metadata from preprocessing. Furthermore, 52.5\% of evaluation samples come from users without positive target-domain feedback before $t_1$. The tables therefore describe a mixture of established-user and cold-start cases. All chronological metrics are averaged over five training seeds.

\begin{table}[H]
\centering
\caption{Dataset 1: Results under the Chronological Split with a Global Training Cutoff}
\label{tab:chrono-results}
\scriptsize
\setlength{\tabcolsep}{3pt}
\resizebox{\linewidth}{!}{%
\begin{tabular}{lrrrrrr}
\toprule
Model & Recall@10 & NDCG@10 & \shortstack[r]{With source\\Recall@10} & \shortstack[r]{With source\\NDCG@10} & \shortstack[r]{Without source\\Recall@10} & \shortstack[r]{Without source\\NDCG@10} \\
\midrule
LLM-S4C & 0.2140 $\pm$ 0.0066 & 0.0983 $\pm$ 0.0045 & 0.2046 $\pm$ 0.0066 & 0.0940 $\pm$ 0.0040 & 0.2229 $\pm$ 0.0167 & 0.1022 $\pm$ 0.0079 \\
LLM-SA & 0.2031 $\pm$ 0.0093 & 0.0932 $\pm$ 0.0049 & 0.1963 $\pm$ 0.0156 & 0.0894 $\pm$ 0.0067 & 0.2096 $\pm$ 0.0074 & 0.0967 $\pm$ 0.0046 \\
LLM-SA-Adapter & 0.2161 $\pm$ 0.0082 & 0.0991 $\pm$ 0.0048 & 0.2065 $\pm$ 0.0060 & 0.0966 $\pm$ 0.0036 & 0.2251 $\pm$ 0.0124 & 0.1014 $\pm$ 0.0069 \\
LLM-SA-TargetOnly & 0.2202 $\pm$ 0.0149 & 0.1030 $\pm$ 0.0066 & 0.2198 $\pm$ 0.0200 & 0.1013 $\pm$ 0.0078 & 0.2206 $\pm$ 0.0146 & 0.1046 $\pm$ 0.0066 \\
LLM-S4C-ShufUser & 0.2082 $\pm$ 0.0059 & 0.0958 $\pm$ 0.0043 & 0.2059 $\pm$ 0.0056 & 0.0935 $\pm$ 0.0042 & 0.2103 $\pm$ 0.0129 & 0.0981 $\pm$ 0.0075 \\
LLM-S4C-TargetOnly & 0.2115 $\pm$ 0.0109 & 0.0975 $\pm$ 0.0059 & 0.2147 $\pm$ 0.0096 & 0.0981 $\pm$ 0.0043 & 0.2086 $\pm$ 0.0130 & 0.0970 $\pm$ 0.0082 \\
SASRec & 0.0751 $\pm$ 0.0106 & 0.0349 $\pm$ 0.0066 & 0.0788 $\pm$ 0.0179 & 0.0379 $\pm$ 0.0098 & 0.0716 $\pm$ 0.0060 & 0.0322 $\pm$ 0.0050 \\
LLM4CDSR-TargetOnly & 0.2252 $\pm$ 0.0066 & 0.1093 $\pm$ 0.0061 & 0.2147 $\pm$ 0.0110 & 0.1020 $\pm$ 0.0063 & 0.2349 $\pm$ 0.0073 & 0.1162 $\pm$ 0.0070 \\
LLM4CDSR & 0.2233 $\pm$ 0.0044 & 0.1091 $\pm$ 0.0025 & 0.2040 $\pm$ 0.0035 & 0.0992 $\pm$ 0.0054 & 0.2414 $\pm$ 0.0090 & 0.1184 $\pm$ 0.0042 \\
\bottomrule
\end{tabular}
}
\par\smallskip\noindent{\footnotesize\textit{Note.} All metrics are averaged over runs with five random seeds. The chronological split contains 11,904 training samples, 1,542 test samples, and 1,273 validation samples. The test set contains 496 users. Of the evaluation samples, 52.5\% come from users with no positive feedback in the target domain before $t_1$. The cutoffs $t_1$ and $t_2$ are 2014-07-15 00:00:00 and 2015-09-17 12:00:00, respectively.}\par
\end{table}

\begin{table}[H]
\centering
\caption{Dataset 1: Paired Bootstrap Tests under the Chronological Split with a Global Training Cutoff}
\label{tab:chrono-bootstrap}
\scriptsize
\setlength{\tabcolsep}{3pt}
\resizebox{\linewidth}{!}{%
\begin{tabular}{lrrrrrr}
\toprule
Comparison & $\Delta$Recall@10 & 95\% bootstrap CI & $p$-value & $\Delta$NDCG@10 & 95\% bootstrap CI & $p$-value \\
\midrule
SASRec \& LLM-SA & -0.1280 & [-0.1548, -0.1012] & 0.0001 & -0.0582 & [-0.0713, -0.0446] & 0.0001 \\
LLM-SA-Adapter \& LLM-SA & 0.0130 & [-0.0058, 0.0306] & 0.1525 & 0.0059 & [-0.0036, 0.0150] & 0.2010 \\
LLM-SA-TargetOnly \& LLM-SA & 0.0171 & [-0.0047, 0.0388] & 0.1219 & 0.0098 & [-0.0013, 0.0210] & 0.0829 \\
LLM-S4C \& LLM-SA & 0.0109 & [-0.0085, 0.0286] & 0.2499 & 0.0051 & [-0.0056, 0.0150] & 0.3217 \\
LLM-S4C-ShufUser \& LLM-SA & 0.0051 & [-0.0143, 0.0236] & 0.5902 & 0.0027 & [-0.0078, 0.0128] & 0.6069 \\
LLM-S4C-TargetOnly \& LLM-SA & 0.0084 & [-0.0121, 0.0280] & 0.4037 & 0.0043 & [-0.0065, 0.0149] & 0.4164 \\
LLM4CDSR \& LLM-SA & 0.0202 & [0.0006, 0.0385] & 0.0375 & 0.0160 & [0.0052, 0.0262] & 0.0034 \\
LLM4CDSR \& LLM4CDSR-TargetOnly & -0.0018 & [-0.0171, 0.0132] & 0.8078 & -0.0001 & [-0.0097, 0.0088] & 0.9727 \\
LLM-S4C \& LLM-SA-TargetOnly & -0.0062 & [-0.0243, 0.0119] & 0.4980 & -0.0048 & [-0.0136, 0.0040] & 0.2830 \\
LLM-S4C \& LLM-S4C-ShufUser & 0.0058 & [-0.0072, 0.0189] & 0.3578 & 0.0024 & [-0.0051, 0.0096] & 0.4840 \\
\bottomrule
\end{tabular}
}
\end{table}

\begin{table}[H]
\centering
\caption{Dataset 1: Results with Popularity-Matched Negatives under the Chronological Split with a Global Training Cutoff}
\label{tab:chrono-bucket-results}
\scriptsize
\setlength{\tabcolsep}{3pt}
\resizebox{\linewidth}{!}{%
\begin{tabular}{lrrrrrr}
\toprule
Model & Recall@10 & NDCG@10 & \shortstack[r]{With source\\Recall@10} & \shortstack[r]{With source\\NDCG@10} & \shortstack[r]{Without source\\Recall@10} & \shortstack[r]{Without source\\NDCG@10} \\
\midrule
LLM-S4C & 0.2445 $\pm$ 0.0105 & 0.1180 $\pm$ 0.0049 & 0.2472 $\pm$ 0.0091 & 0.1212 $\pm$ 0.0054 & 0.2420 $\pm$ 0.0166 & 0.1150 $\pm$ 0.0069 \\
LLM-SA & 0.2333 $\pm$ 0.0098 & 0.1124 $\pm$ 0.0062 & 0.2389 $\pm$ 0.0119 & 0.1166 $\pm$ 0.0066 & 0.2281 $\pm$ 0.0120 & 0.1085 $\pm$ 0.0075 \\
LLM-SA-Adapter & 0.2481 $\pm$ 0.0092 & 0.1174 $\pm$ 0.0017 & 0.2606 $\pm$ 0.0140 & 0.1249 $\pm$ 0.0032 & 0.2364 $\pm$ 0.0056 & 0.1104 $\pm$ 0.0029 \\
LLM-SA-TargetOnly & 0.2511 $\pm$ 0.0076 & 0.1226 $\pm$ 0.0037 & 0.2609 $\pm$ 0.0101 & 0.1269 $\pm$ 0.0046 & 0.2420 $\pm$ 0.0069 & 0.1185 $\pm$ 0.0043 \\
LLM-S4C-ShufUser & 0.2424 $\pm$ 0.0089 & 0.1176 $\pm$ 0.0033 & 0.2434 $\pm$ 0.0132 & 0.1203 $\pm$ 0.0042 & 0.2414 $\pm$ 0.0120 & 0.1150 $\pm$ 0.0064 \\
LLM-S4C-TargetOnly & 0.2427 $\pm$ 0.0118 & 0.1176 $\pm$ 0.0061 & 0.2515 $\pm$ 0.0163 & 0.1241 $\pm$ 0.0078 & 0.2344 $\pm$ 0.0114 & 0.1115 $\pm$ 0.0060 \\
SASRec & 0.1022 $\pm$ 0.0221 & 0.0485 $\pm$ 0.0147 & 0.1021 $\pm$ 0.0200 & 0.0499 $\pm$ 0.0157 & 0.1022 $\pm$ 0.0249 & 0.0471 $\pm$ 0.0143 \\
LLM4CDSR-TargetOnly & 0.2382 $\pm$ 0.0042 & 0.1197 $\pm$ 0.0054 & 0.2327 $\pm$ 0.0104 & 0.1132 $\pm$ 0.0056 & 0.2435 $\pm$ 0.0074 & 0.1258 $\pm$ 0.0087 \\
LLM4CDSR & 0.2383 $\pm$ 0.0055 & 0.1212 $\pm$ 0.0039 & 0.2263 $\pm$ 0.0098 & 0.1159 $\pm$ 0.0054 & 0.2495 $\pm$ 0.0088 & 0.1261 $\pm$ 0.0039 \\
\bottomrule
\end{tabular}
}
\par\smallskip\noindent{\footnotesize\textit{Note.} All metrics are averaged over runs with five random seeds.}\par
\end{table}

\begin{table}[H]
\centering
\caption{Dataset 1: Paired Bootstrap Tests with Popularity-Matched Negatives under the Chronological Split with a Global Training Cutoff}
\label{tab:chrono-bucket-bootstrap}
\scriptsize
\setlength{\tabcolsep}{3pt}
\resizebox{\linewidth}{!}{%
\begin{tabular}{lrrrrrr}
\toprule
Comparison & $\Delta$Recall@10 & 95\% bootstrap CI & $p$-value & $\Delta$NDCG@10 & 95\% bootstrap CI & $p$-value \\
\midrule
SASRec \& LLM-SA & -0.1311 & [-0.1609, -0.1009] & 0.0001 & -0.0640 & [-0.0812, -0.0461] & 0.0001 \\
LLM-SA-Adapter \& LLM-SA & 0.0148 & [-0.0038, 0.0337] & 0.1237 & 0.0050 & [-0.0048, 0.0146] & 0.3041 \\
LLM-SA-TargetOnly \& LLM-SA & 0.0178 & [-0.0011, 0.0373] & 0.0692 & 0.0102 & [-0.0008, 0.0216] & 0.0724 \\
LLM-S4C \& LLM-SA & 0.0112 & [-0.0096, 0.0313] & 0.2844 & 0.0056 & [-0.0060, 0.0167] & 0.3296 \\
LLM-S4C-ShufUser \& LLM-SA & 0.0091 & [-0.0119, 0.0298] & 0.3892 & 0.0052 & [-0.0065, 0.0165] & 0.3719 \\
LLM-S4C-TargetOnly \& LLM-SA & 0.0093 & [-0.0107, 0.0299] & 0.3545 & 0.0052 & [-0.0066, 0.0167] & 0.3645 \\
LLM4CDSR \& LLM-SA & 0.0049 & [-0.0158, 0.0254] & 0.6412 & 0.0088 & [-0.0033, 0.0207] & 0.1556 \\
LLM4CDSR \& LLM4CDSR-TargetOnly & 0.0000 & [-0.0136, 0.0139] & 0.9976 & 0.0015 & [-0.0072, 0.0102] & 0.7441 \\
LLM-S4C \& LLM-SA-TargetOnly & -0.0066 & [-0.0226, 0.0099] & 0.4103 & -0.0046 & [-0.0125, 0.0033] & 0.2402 \\
LLM-S4C \& LLM-S4C-ShufUser & 0.0021 & [-0.0143, 0.0179] & 0.7897 & 0.0004 & [-0.0075, 0.0078] & 0.9190 \\
\bottomrule
\end{tabular}
}
\end{table}

With random negatives, the Recall@10 interval for LLM4CDSR minus LLM4CDSR-TargetOnly is $[-0.0171,\,0.0132]$; the interval with popularity-matched negatives is $[-0.0136,\,0.0139]$. These estimates do not detect a difference. For LLM-S4C minus LLM-SA-TargetOnly, the Recall@10 intervals are $[-0.0243,\,0.0119]$ with random negatives and $[-0.0226,\,0.0099]$ with popularity-matched negatives. The user-matching comparison also spans zero under both candidate schemes. The LLM-SA-TargetOnly improvement over LLM-SA is 1.71 percentage points with random negatives and 1.78 percentage points with popularity-matched negatives, with intervals $[-0.0047,\,0.0388]$ and $[-0.0011,\,0.0373]$. The chronological evidence leaves this user-parameter effect uncertain.

\section{Paired Bootstrap Procedure}\label{app:bootstrap-procedure}

We use a paired user-cluster bootstrap to compute confidence intervals and two-sided $p$-values for the model comparisons.

\textbf{Paired bootstrap significance test.} To test whether methods differ in performance, we record the user ID, target item ID, Recall@10, NDCG@10, and group information for each test sample and store the results separately for each model and random seed. For a given model and any two methods being compared, we first average each method's metric values across random seeds for each test sample and then calculate the difference between the two averages. The formulas are as follows:

\begin{align*}
\bar m_i^{(M,k)}
&=\frac{1}{|S_M|}
\sum_{s\in S_M}m_{i,s}^{(M,k)},
\\
d_i^{(k)}
&=\bar m_i^{(M_1,k)}-\bar m_i^{(M_2,k)}.
\end{align*}

Here, $M\in\{M_1,M_2\}$ denotes a method being compared, $k\in\{\mathrm{Recall@10},\mathrm{NDCG@10}\}$ is the evaluation metric, $i$ is the test sample index, $S_M$ is the set of random seeds used for method $M$, and $|S_M|$ is the number of seeds. $m_{i,s}^{(M,k)}$ is the value of metric $k$ for test sample $i$ under random seed $s$ for method $M$, $\bar m_i^{(M,k)}$ is the corresponding value averaged across random seeds, and $d_i^{(k)}$ is the metric difference between the two methods for test sample $i$.

We perform 10,000 rounds of paired user-cluster bootstrap resampling~\cite{efron1979bootstrap}. In each round, we draw training seeds with replacement, keeping the original number of seeds for each model. For LLM4CDSR and LLM4CDSR-NoSrc-at-Test, we resample the matched training seeds together because the two settings use the same trained checkpoints. For the other comparisons, we draw seeds separately for each model. We then draw $|\mathcal{U}|$ users with replacement from the set of users in the paired test set, $\mathcal{U}$, and use the same user draws for both models. Each time a user is drawn, all of that user's paired test interactions are included. In round $b$, we average each model's metric values for each interaction over the resampled training seeds, then average the paired differences over the $N_b$ interactions drawn in that round. We use the 2.5th and 97.5th percentiles of the resulting mean differences to construct a marginal 95\% confidence interval. For the two-sided test, the null hypothesis is that the two methods have the same overall performance. We center each bootstrap mean difference by subtracting the original observed mean difference. We then compare the absolute centered differences with the absolute observed difference to compute the two-sided $p$-value, as shown below.

\begin{align}
d'^{(k)}_{i,b}
&=\frac{1}{|S_{M_1}|}
\sum_{s\in S_{M_1,b}}m_{i,s}^{(M_1,k)}
-\frac{1}{|S_{M_2}|}
\sum_{s\in S_{M_2,b}}m_{i,s}^{(M_2,k)},
\notag\\
\widehat{\Delta}^{(k)}
&=\frac{1}{N}\sum_{i\in\mathcal{I}}d_i^{(k)},
\qquad
\widehat{\Delta}_b^{*(k)}
=\frac{1}{N_b}\sum_{u\in\mathcal{U}}\omega_{u,b}
\sum_{i\in I_u}d'^{(k)}_{i,b},
\label{eq:bootstrap-mean}\\
CI_{95\%}^{(k)}
&=\big[
Q_{0.025}(\{\widehat{\Delta}_b^{*(k)}\}_{b=1}^{B}),
\ Q_{0.975}(\{\widehat{\Delta}_b^{*(k)}\}_{b=1}^{B})
\big],
\label{eq:bootstrap-ci}\\
\widetilde{\Delta}_b^{*(k)}
&=\frac{1}{N_b}\sum_{j=1}^{N_b}
\left(
d'^{(k)}_{i_{b,j},b}-\widehat{\Delta}^{(k)}
\right),
\notag\\
p^{(k)}
&=\frac{
1+\sum_{b=1}^{B}
\mathbb{I}\left(
|\widetilde{\Delta}_b^{*(k)}|
\geq
|\widehat{\Delta}^{(k)}|
\right)
}{B+1}.
\label{eq:bootstrap-p}
\end{align}
Here, $N$ is the number of paired test interactions before resampling, and $d'^{(k)}_{i,b}$ is the metric difference between the two methods for test sample $i$ in bootstrap round $b$. $N_b=\sum_{u\in\mathcal{U}}\omega_{u,b}\,|I_u|$ is the number of interactions contributed by the users sampled in round $b$, where $\omega_{u,b}$ is the number of times user $u$ is drawn in that round and $\sum_{u}\omega_{u,b}=|\mathcal{U}|$. $I_u$ denotes the set of test interactions of user $u$ in the paired test set. $S_M$ is the random seed set for method $M$, and $|S_M|$ is the number of seeds. $S_{M_1,b}$ and $S_{M_2,b}$ denote the seeds resampled for methods $M_1$ and $M_2$ in round $b$, respectively; $|S_{M_1}|$ and $|S_{M_2}|$ are the corresponding original seed counts. $B=10{,}000$ is the number of bootstrap resampling rounds, and $b=1,\ldots,B$ indexes these rounds. $I_{b,j}$ is the index of the $j$th interaction in the resampled list for round $b$. $\widehat\Delta^{(k)}$ is the original observed mean metric difference, and $\widehat\Delta_b^{*(k)}$ is the mean metric difference obtained in bootstrap round $b$. $Q_\alpha(\cdot)$ denotes the $\alpha$ quantile, and $CI_{95\%}^{(k)}$ is the 95\% confidence interval. $\widetilde\Delta_b^{*(k)}$ is the centered mean metric difference in round $b$, $\mathbb I$ denotes the indicator function, and $p^{(k)}$ is the two-sided $p$-value. Where indicated in the results tables, we apply Holm correction to the $p$-values for multiple comparisons~\cite{holm1979sequential}.

In the paired-comparison tables, each paired difference is the score of the first model minus that of the second model.

\section{Exploratory Architecture Observations}\label{app:architecture-observations}

During the construction of the joint item--user model, restricting source data to overlapping users leads to gating weights $g_{\mathrm{source}}$ and $g_{\mathrm{target}}$ close to 1, emphasizing the domain-specific adapters. Retaining additional source-only users gives gating weights between approximately 0.4 and 0.6. Adding user embeddings also shifts weight toward the domain-specific branches. These observations describe how the fitted architecture uses its branches under different data configurations. They do not, without corresponding performance contrasts and uncertainty, establish a cross-domain mapping mechanism or identify which branch contains transferable knowledge.

\section{Exploratory User-Side Adversarial Alignment}\label{app:adversarial-alignment}

An exploratory construction uses source-domain LLM-SA user representations with a dual-projection encoder and two domain discriminators. A shared branch is trained with a gradient reversal layer (GRL)~\cite{ganin2016domain}; a domain-specific branch uses ordinary domain classification loss. Permuting the assignments of source users to target users leaves the observed mean gain close to that of the original pairings. Without an uncertainty estimate and a positive-control analysis, this observation does not establish either the absence of user-level transfer or a regularization-only explanation.

Two gated-injection experiments add a projected source representation to the target sequence vector: $\mathbf u_{\mathrm{target}}=\mathbf u_{\mathrm{srs\_target}}+g\,\operatorname{proj}(\mathbf u_{\mathrm{src\_share}})$, with $g\in(0,1)$. The fitted gate is close to zero when the injected representation is taken from the GRL-trained shared branch, and close to 0.97 when the original source LLM-SA vector is injected; performance declines in the latter case. The gate values show how the fitted model weights these branches. They do not by themselves demonstrate that adversarial learning has removed individual preference information or that the alternative branch is fitting noise. We retain these observations as exploratory implementation diagnostics.

\section{Evaluation Results for User Subgroups}\label{app:subgroup-results}

The following random-split analyses use Dataset 1 users with source-domain histories. History-length bins and source-availability bins are separate stratifications. The earliest-interaction subset includes one evaluation interaction per user, whereas the other analyses can contain multiple interactions from the same user. We compute the subgroup confidence intervals using the paired user-cluster bootstrap described in Appendix~\ref{app:bootstrap-procedure}. Within each subgroup, we resample users with replacement and retain all paired test interactions in that subgroup each time a user is drawn.

\begin{table}[!htbp]
\centering
\caption{Dataset 1: Results by Target-Domain History Length}
\label{tab:subgroup-target-history}
\scriptsize
\setlength{\tabcolsep}{3pt}
\resizebox{\linewidth}{!}{%
\begin{tabular}{lrrrrrr}
\toprule
Model & $\leq 3$ Recall@10 & $\leq 3$ NDCG@10 & 4--10 Recall@10 & 4--10 NDCG@10 & $>10$ Recall@10 & $>10$ NDCG@10 \\
\midrule
LLM-SA & 0.2800 $\pm$ 0.0142 & 0.1457 $\pm$ 0.0089 & 0.3266 $\pm$ 0.0323 & 0.1571 $\pm$ 0.0166 & 0.3902 $\pm$ 0.0159 & 0.1933 $\pm$ 0.0100 \\
SASRec & 0.2392 $\pm$ 0.0189 & 0.1371 $\pm$ 0.0122 & 0.2125 $\pm$ 0.0128 & 0.1181 $\pm$ 0.0039 & 0.3107 $\pm$ 0.0288 & 0.1654 $\pm$ 0.0142 \\
LLM-SA-Adapter & 0.3031 $\pm$ 0.0223 & 0.1534 $\pm$ 0.0116 & 0.3414 $\pm$ 0.0184 & 0.1660 $\pm$ 0.0118 & 0.3948 $\pm$ 0.0135 & 0.2035 $\pm$ 0.0126 \\
LLM-SA-UserOnly & 0.3208 $\pm$ 0.0145 & 0.1754 $\pm$ 0.0108 & 0.3469 $\pm$ 0.0155 & 0.1819 $\pm$ 0.0158 & 0.4078 $\pm$ 0.0227 & 0.2317 $\pm$ 0.0126 \\
LLM-S4C & 0.3077 $\pm$ 0.0218 & 0.1652 $\pm$ 0.0107 & 0.3563 $\pm$ 0.0254 & 0.1846 $\pm$ 0.0131 & 0.4160 $\pm$ 0.0123 & 0.2394 $\pm$ 0.0116 \\
LLM-SA-ShufItem & 0.2908 $\pm$ 0.0182 & 0.1484 $\pm$ 0.0123 & 0.3570 $\pm$ 0.0162 & 0.1750 $\pm$ 0.0063 & 0.3915 $\pm$ 0.0133 & 0.1901 $\pm$ 0.0058 \\
LLM-SA-TargetOnly & 0.3008 $\pm$ 0.0193 & 0.1648 $\pm$ 0.0082 & 0.3656 $\pm$ 0.0323 & 0.1877 $\pm$ 0.0117 & 0.4072 $\pm$ 0.0193 & 0.2286 $\pm$ 0.0112 \\
LLM-SA-RandUser & 0.2954 $\pm$ 0.0309 & 0.1524 $\pm$ 0.0232 & 0.3672 $\pm$ 0.0252 & 0.1934 $\pm$ 0.0137 & 0.4039 $\pm$ 0.0172 & 0.2154 $\pm$ 0.0049 \\
LLM-S4C-ShufUser & 0.3038 $\pm$ 0.0091 & 0.1651 $\pm$ 0.0069 & 0.3371 $\pm$ 0.0268 & 0.1786 $\pm$ 0.0157 & 0.4257 $\pm$ 0.0224 & 0.2434 $\pm$ 0.0141 \\
LLM-S4C-TargetOnly & 0.2927 $\pm$ 0.0210 & 0.1592 $\pm$ 0.0116 & 0.3504 $\pm$ 0.0239 & 0.1863 $\pm$ 0.0145 & 0.4176 $\pm$ 0.0202 & 0.2349 $\pm$ 0.0155 \\
LLM-S4C-Target-WD & 0.3069 $\pm$ 0.0221 & 0.1603 $\pm$ 0.0105 & 0.3535 $\pm$ 0.0313 & 0.1841 $\pm$ 0.0161 & 0.4241 $\pm$ 0.0156 & 0.2277 $\pm$ 0.0089 \\
LLM-ESR & 0.2962 $\pm$ 0.0054 & 0.1552 $\pm$ 0.0060 & 0.3945 $\pm$ 0.0314 & 0.2044 $\pm$ 0.0191 & 0.3609 $\pm$ 0.0129 & 0.1745 $\pm$ 0.0142 \\
LLM4CDSR & 0.3262 $\pm$ 0.0150 & 0.1807 $\pm$ 0.0105 & 0.4047 $\pm$ 0.0150 & 0.2242 $\pm$ 0.0081 & 0.4137 $\pm$ 0.0122 & 0.2127 $\pm$ 0.0095 \\
LLM4CDSR-w/o Profile & 0.3285 $\pm$ 0.0044 & 0.1784 $\pm$ 0.0034 & 0.4109 $\pm$ 0.0211 & 0.2197 $\pm$ 0.0122 & 0.4124 $\pm$ 0.0241 & 0.2078 $\pm$ 0.0162 \\
LLM4CDSR-TargetOnly & 0.3200 $\pm$ 0.0157 & 0.1882 $\pm$ 0.0144 & 0.3969 $\pm$ 0.0167 & 0.2186 $\pm$ 0.0064 & 0.4072 $\pm$ 0.0132 & 0.2069 $\pm$ 0.0042 \\
LLM4CDSR-ShufUser & 0.3177 $\pm$ 0.0199 & 0.1770 $\pm$ 0.0101 & 0.3969 $\pm$ 0.0204 & 0.2165 $\pm$ 0.0136 & 0.3993 $\pm$ 0.0114 & 0.2106 $\pm$ 0.0070 \\
LLM4CDSR-NoSrc-at-Test & 0.3292 $\pm$ 0.0148 & 0.1849 $\pm$ 0.0145 & 0.4188 $\pm$ 0.0139 & 0.2314 $\pm$ 0.0099 & 0.4111 $\pm$ 0.0101 & 0.2138 $\pm$ 0.0099 \\
LLM4CDSR-AuxOnly & 0.3285 $\pm$ 0.0316 & 0.1913 $\pm$ 0.0133 & 0.4094 $\pm$ 0.0190 & 0.2235 $\pm$ 0.0120 & 0.4104 $\pm$ 0.0086 & 0.2102 $\pm$ 0.0060 \\
\bottomrule
\end{tabular}
}
\par\smallskip\noindent{\footnotesize\textit{Note.} These results include only samples from users with source-domain interaction histories.}\par
\end{table}

\begin{table}[!htbp]
\centering
\caption{Dataset 1: Results by Number of Available Source-Domain Items}
\label{tab:subgroup-source-items}
\scriptsize
\setlength{\tabcolsep}{3pt}
\resizebox{\linewidth}{!}{%
\begin{tabular}{lrrrrrr}
\toprule
Model & $\leq 3$ Recall@10 & $\leq 3$ NDCG@10 & 4--10 Recall@10 & 4--10 NDCG@10 & $>10$ Recall@10 & $>10$ NDCG@10 \\
\midrule
LLM-SA & 0.3268 $\pm$ 0.0035 & 0.1686 $\pm$ 0.0057 & 0.3775 $\pm$ 0.0294 & 0.1859 $\pm$ 0.0154 & 0.3040 $\pm$ 0.0195 & 0.1390 $\pm$ 0.0125 \\
SASRec & 0.2775 $\pm$ 0.0160 & 0.1602 $\pm$ 0.0055 & 0.2919 $\pm$ 0.0207 & 0.1580 $\pm$ 0.0101 & 0.1657 $\pm$ 0.0291 & 0.0761 $\pm$ 0.0148 \\
LLM-SA-Adapter & 0.3559 $\pm$ 0.0152 & 0.1838 $\pm$ 0.0104 & 0.3793 $\pm$ 0.0117 & 0.1911 $\pm$ 0.0171 & 0.2949 $\pm$ 0.0087 & 0.1382 $\pm$ 0.0122 \\
LLM-SA-UserOnly & 0.3526 $\pm$ 0.0155 & 0.1986 $\pm$ 0.0124 & 0.4081 $\pm$ 0.0273 & 0.2269 $\pm$ 0.0167 & 0.3234 $\pm$ 0.0196 & 0.1620 $\pm$ 0.0124 \\
LLM-S4C & 0.3559 $\pm$ 0.0182 & 0.1998 $\pm$ 0.0090 & 0.4045 $\pm$ 0.0184 & 0.2217 $\pm$ 0.0100 & 0.3286 $\pm$ 0.0347 & 0.1677 $\pm$ 0.0156 \\
LLM-SA-ShufItem & 0.3516 $\pm$ 0.0084 & 0.1779 $\pm$ 0.0071 & 0.3829 $\pm$ 0.0191 & 0.1877 $\pm$ 0.0077 & 0.2994 $\pm$ 0.0104 & 0.1387 $\pm$ 0.0059 \\
LLM-SA-TargetOnly & 0.3512 $\pm$ 0.0140 & 0.1982 $\pm$ 0.0120 & 0.4117 $\pm$ 0.0315 & 0.2179 $\pm$ 0.0116 & 0.3189 $\pm$ 0.0247 & 0.1615 $\pm$ 0.0137 \\
LLM-SA-RandUser & 0.3479 $\pm$ 0.0152 & 0.1829 $\pm$ 0.0093 & 0.4036 $\pm$ 0.0339 & 0.2139 $\pm$ 0.0208 & 0.3257 $\pm$ 0.0294 & 0.1705 $\pm$ 0.0174 \\
LLM-S4C-ShufUser & 0.3610 $\pm$ 0.0080 & 0.2041 $\pm$ 0.0061 & 0.3941 $\pm$ 0.0190 & 0.2165 $\pm$ 0.0108 & 0.3126 $\pm$ 0.0124 & 0.1619 $\pm$ 0.0118 \\
LLM-S4C-TargetOnly & 0.3516 $\pm$ 0.0122 & 0.1965 $\pm$ 0.0101 & 0.3955 $\pm$ 0.0221 & 0.2170 $\pm$ 0.0107 & 0.3223 $\pm$ 0.0200 & 0.1675 $\pm$ 0.0122 \\
LLM-S4C-Target-WD & 0.3641 $\pm$ 0.0137 & 0.1964 $\pm$ 0.0081 & 0.3928 $\pm$ 0.0328 & 0.2095 $\pm$ 0.0135 & 0.3326 $\pm$ 0.0170 & 0.1631 $\pm$ 0.0116 \\
LLM-ESR & 0.3474 $\pm$ 0.0124 & 0.1756 $\pm$ 0.0082 & 0.3937 $\pm$ 0.0193 & 0.2050 $\pm$ 0.0106 & 0.3051 $\pm$ 0.0065 & 0.1480 $\pm$ 0.0158 \\
LLM4CDSR & 0.3934 $\pm$ 0.0160 & 0.2136 $\pm$ 0.0076 & 0.4225 $\pm$ 0.0178 & 0.2318 $\pm$ 0.0141 & 0.3086 $\pm$ 0.0140 & 0.1557 $\pm$ 0.0065 \\
LLM4CDSR-w/o Profile & 0.3920 $\pm$ 0.0153 & 0.2067 $\pm$ 0.0070 & 0.4333 $\pm$ 0.0140 & 0.2328 $\pm$ 0.0130 & 0.3086 $\pm$ 0.0167 & 0.1526 $\pm$ 0.0112 \\
LLM4CDSR-TargetOnly & 0.3723 $\pm$ 0.0152 & 0.2040 $\pm$ 0.0077 & 0.4324 $\pm$ 0.0188 & 0.2372 $\pm$ 0.0110 & 0.3154 $\pm$ 0.0178 & 0.1650 $\pm$ 0.0087 \\
LLM4CDSR-ShufUser & 0.3737 $\pm$ 0.0258 & 0.2012 $\pm$ 0.0113 & 0.4252 $\pm$ 0.0351 & 0.2359 $\pm$ 0.0249 & 0.3040 $\pm$ 0.0301 & 0.1602 $\pm$ 0.0074 \\
LLM4CDSR-NoSrc-at-Test & 0.3883 $\pm$ 0.0089 & 0.2123 $\pm$ 0.0076 & 0.4333 $\pm$ 0.0287 & 0.2359 $\pm$ 0.0181 & 0.3280 $\pm$ 0.0087 & 0.1722 $\pm$ 0.0062 \\
LLM4CDSR-AuxOnly & 0.3779 $\pm$ 0.0201 & 0.2066 $\pm$ 0.0112 & 0.4441 $\pm$ 0.0141 & 0.2462 $\pm$ 0.0068 & 0.3234 $\pm$ 0.0174 & 0.1648 $\pm$ 0.0031 \\
\bottomrule
\end{tabular}
}
\par\smallskip\noindent{\footnotesize\textit{Note.} These results include only samples from users with source-domain interaction histories.}\par
\end{table}

\begin{table}[!htbp]
\centering
\caption{Dataset 1: Results for Each User's Earliest Evaluation Interaction}
\label{tab:subgroup-earliest}
\scriptsize
\setlength{\tabcolsep}{3pt}
\resizebox{\linewidth}{!}{%
\begin{tabular*}{\wd\targetOnlyComparisonTableBox}{@{\extracolsep{\fill}}lrr@{}}
\toprule
Model & Recall@10 & NDCG@10 \\
\midrule
LLM-SA & 0.3007 $\pm$ 0.0202 & 0.1492 $\pm$ 0.0133 \\
SASRec & 0.2269 $\pm$ 0.0193 & 0.1290 $\pm$ 0.0086 \\
LLM-SA-Adapter & 0.3209 $\pm$ 0.0135 & 0.1564 $\pm$ 0.0096 \\
LLM-SA-UserOnly & 0.3194 $\pm$ 0.0219 & 0.1700 $\pm$ 0.0152 \\
LLM-S4C & 0.3205 $\pm$ 0.0263 & 0.1683 $\pm$ 0.0098 \\
LLM-SA-ShufItem & 0.3149 $\pm$ 0.0251 & 0.1589 $\pm$ 0.0124 \\
LLM-SA-TargetOnly & 0.3246 $\pm$ 0.0417 & 0.1729 $\pm$ 0.0180 \\
LLM-SA-RandUser & 0.3373 $\pm$ 0.0259 & 0.1740 $\pm$ 0.0182 \\
LLM-S4C-ShufUser & 0.3052 $\pm$ 0.0129 & 0.1624 $\pm$ 0.0066 \\
LLM-S4C-TargetOnly & 0.3086 $\pm$ 0.0179 & 0.1645 $\pm$ 0.0089 \\
LLM-S4C-Target-WD & 0.3231 $\pm$ 0.0242 & 0.1678 $\pm$ 0.0130 \\
LLM-ESR & 0.3687 $\pm$ 0.0218 & 0.1924 $\pm$ 0.0152 \\
LLM4CDSR & 0.3575 $\pm$ 0.0189 & 0.2005 $\pm$ 0.0126 \\
LLM4CDSR-w/o Profile & 0.3799 $\pm$ 0.0202 & 0.2029 $\pm$ 0.0117 \\
LLM4CDSR-TargetOnly & 0.3672 $\pm$ 0.0155 & 0.2093 $\pm$ 0.0087 \\
LLM4CDSR-ShufUser & 0.3500 $\pm$ 0.0315 & 0.2010 $\pm$ 0.0184 \\
LLM4CDSR-NoSrc-at-Test & 0.3739 $\pm$ 0.0113 & 0.2147 $\pm$ 0.0135 \\
LLM4CDSR-AuxOnly & 0.3754 $\pm$ 0.0280 & 0.2193 $\pm$ 0.0171 \\
\bottomrule
\end{tabular*}%
}
\par\smallskip\noindent{\footnotesize\textit{Note.} Only the earliest evaluation interaction is retained for each user. These results include only samples from users with source-domain interaction histories.}\par
\end{table}

\end{document}